\documentclass[prd, superscriptaddress]{revtex4-2}
\makeatletter
\let\frontmatter@title@above=\relax
\makeatother

\usepackage{graphicx}
\usepackage{dcolumn}
\usepackage{bm}
\usepackage{longtable}
\usepackage{float,color}
\usepackage{subfigure}
\usepackage{overpic}
\usepackage{changepage}
\usepackage{mhchem}
\usepackage{fancyhdr} 
\usepackage{hyperref}

\def\simge{\mathrel{\rlap{\raise 0.511ex
       \hbox{$>$}}{\lower 0.511ex \hbox{$\sim$}}}}
\def\simle{\mathrel{\rlap{\raise 0.511ex
        \hbox{$<$}}{\lower 0.511ex \hbox{$\sim$}}}}
    
\begin{document}
\title{\vspace{-1.5cm} Causal Limits on Neutron Star Observables}

\author{Boyang Sun}
\author{James M. Lattimer}
\affiliation{Department of Physics \& Astronomy, Stony Brook University, Stony Brook, NY 11794 USA}
\date{\today}

\begin{abstract}
Based on fundamental physical assumptions, i.e., the validity of general relativity, causality and thermodynamic stability, and constraints from astronomical inferences of neutron star masses, we show there exist general bounds for neutron star masses and radii satisfied by all neutron star equations of state (EOSs) as long as they satisfy causality and thermodynamic stability. Two classes of bounds are identified, the first being a self-bound star in which the energy density is finite at the surface where the pressure vanishes, and the normal neutron star case having a low-density surface region with a fixed, known, EOS. Using sound speed $c_s$ as a control variable, and applying Pontryagin's principle from optimal control theory, extremization results in the so-called bang-bang solution, which specifies that the resulting limiting EOS either has $c_s=c$ or $c_s=0$ for all energy densities greater than zero in the self-bound case and $\mathcal{E}_{low}$ in the normal neutron star case.  We determine minimum and maximum radii, moments of inertia, tidal deformabilities, baryon numbers, and binding energies, as well as the maximum compactness and spin rate of uniformly rotating stars, as functions of central energy density or neutron star mass.   Our results not only provide a solid basis for many often-used conjectures and methods, but also serve as an application of optimal control theory in nuclear astrophysics.  These general limits have significant application to inferences of neutron star properties from radio, X-ray and gravitational-wave observations.
\end{abstract}
\maketitle

\section{Introduction}

Neutron stars (NSs) provide a unique probe of ultra-dense matter in a regime where quantum chromodynamics (QCD) is strongly coupled and nonperturbative. Over the past decade, X-ray emission measurements of NS mass and radius by the Neutron Star Interior Composition ExploreR (NICER) and gravitational-wave detections of tidal deformability by LIGO and Virgo have increasingly been used to constrain the equation of state (EOS) of such matter \cite{Miller2026NICER, abbott2018gw170817, De2018, Raaijmakers_2021, Rutherford_2024}. However, these studies generally do not take into account fundamental limits to the ranges of stellar observables such as radii permitted by fundamental physics independently of uncertain microscopic descriptions of matter. Causality and thermodynamic stability (i.e., Le Chatelier's Principle) provide particularly powerful constraints because they remain applicable at densities beyond those accessible to terrestrial experiments. 
As a result, NS mass and radius confidence regions inferred from observations often violate these fundamentals, so subsequent EOS constraints obtained from them are suspect.

Early studies by Sabbadini and Hartle  \cite{Hartle1973} estimated the upper bound on the NS mass $M_{\rm max}$ in the case the crust mass is considered negligible. More recent studies additionally incorporate knowledge of the EOS up to the vicinity of the nuclear saturation density (energy density $\mathcal{E}_s\simeq150$ MeV fm$^{-3}$; this region partly corresponds to the neutron star crust) together with the assumptions of causality and thermodynamic stability at higher densities. Rhoades and Ruffini \cite{Rhoades1974} showed that a necessary condition for the determination of the largest NS mass is obtained by adopting the maximally stiff causal EOS above a density (${\mathcal E}_{low}$) for which the EOS is known. Related constructions have since been used to estimate maximal compactness, minimum rotation periods, and bounds on stellar radii \cite{Buchdahl1959,Koranda1997,Lattimer2011}. 

These constructions, however, have generally been introduced as a physically motivated ansatz or inferred from numerical searches rather than derived as global solutions of a general extremization problem \cite{Drischler_2021}. Hartle explicitly noted this limitation, arguing that the Rhoades-Ruffini derivation “was incomplete because they did not fully examine the solutions of the extremum conditions which arose from their variational problem” \cite{Hartle1978}. It has also remained unclear whether the same extremal structure extends to other NS observables and whether it remains valid when a finite-pressure low-density region is retained.
The purpose of this letter is to establish that the Rhoades-Ruffini conjecture is not only a necessary condition, but is also the sufficient condition, for extremization of not only the mass, but also other observable quantities such as the radius, moment of inertia, binding energy and tidal deformability.
We consider both the {\it self-bound case} in which the surface energy density is finite, and the {\it normal neutron star case} in which a fixed low-density region with a known EOS is assumed for $\mathcal E,\mathcal E_{low}$.

We follow the lead of Ref. \cite{Rhoades1974} and formulate the extremization as an optimal control theory problem using $u=c_s^2/c^2=dP/d\mathcal E$ as the control variable, with thermodynamic stability and causality requiring $0\leq u\leq1$. Pontryagin’s principle results in the necessary condition that extremal candidate EOSs consist of maximally stiff ($u=1$) segments and constant-pressure ($u=0$) density discontinuities. There are an infinite number of such solutions, but we demonstrate the sufficient condition for the true extremization by calculating the corresponding Hamiltonians and switching functions, and extend the formulation to other observables in both self-bound stars and normal NSs. We further examine their consistency with perturbative-QCD (pQCD) constraints and find that consistency results only in very small modifications.

It will also be demonstrated that the existence of a maximum mass, and a maximal compactness, do not result from or are unique to general relativity, but also apply to Newtonian gravity and to certain alternative gravitational theories.  They are also shown to apply to dark-matter-admixed neutron stars, depending on the assumed dark-matter properties. 
The corresponding Newtonian limits for neutron star properties, including the maximum mass and compactness, will be presented.

\section{Optimal Control and Candidate Extremal EOSs}
We consider neutron star matter to have zero temperature and to be in beta- or weak interaction-equilibrium, so that the EOS is barotropic with the pressure $P$ being solely a function of the mass-energy density $\mathcal{E}$.  We choose to vary equations of state through the control variable $u=c_s^2/c^2=dP/d\mathcal{E}$, where $c_s$ is the sound speed
.  The EOS, and $u$, is constrained to obey LeChatlier's Principle and causality, so that $u\in{\cal U}=[0,1].$

The Tolman-Oppenheimer-Volkoff (TOV) equations governing stellar structure are
\begin{equation}
    {dP\over dr}=-{G\over c^2}{(\mathcal{E}+P)(mc^2+4\pi r^3P)\over r(rc^2-2Gm)}\equiv A(P,\mathcal{E},m,r),\qquad {dm\over dr}=4\pi r^2{\mathcal{E}\over c^2}\equiv B(\mathcal{E},r).
\label{eq:TOV}\end{equation}  
By choosing $\mathcal{E}$ as the independent variable, the above may be written as
\begin{equation}
    {dr\over d\mathcal{E}}={u\over A}.\qquad{dm\over d\mathcal{E}}={uB\over A}.
\end{equation}

The goal is the extremization of a NS observable $Q$, such as the total mass $M$ or the radius $R$.  This is a standard problem in optimal control theory, where $Q$ is known as the {\it payoff functional}, which can be written as \cite{pontryagin1962mathematical}
\begin{equation}
    Q = \Phi_Q(\boldsymbol{x}(\mathcal E_0), \mathcal E_0)+\int_{\mathcal E_0}^{\mathcal E_f} \phi_Q(\boldsymbol{x}(\mathcal E),u(\mathcal E),\mathcal E)d\mathcal E,\label{eq:J}
\end{equation} 
where $\Phi_Q$ represents the portion of $Q$ contained outside the outer boundary $\mathcal E_0$. $\mathcal E_f$ is the inner boundary and $\phi_Q$ is known as the {\it running payoff}.  The extremization of $Q$ 
is equivalent to the extremization of the associated Hamiltonian
\begin{equation}
H_Q(\boldsymbol{x}(\mathcal E), u(\mathcal E), {\boldsymbol y}_Q(\mathcal E), \mathcal E) = \boldsymbol{y}_Q\cdot{\bf f}(\boldsymbol{x}(\mathcal E),u(\mathcal E)) + \phi_Q(\boldsymbol{x}(t),u(\mathcal E),\mathcal E),
\label{eq:ham}\end{equation}
with state variable vector $\boldsymbol{x}$, the evolution of the system ${\bf f} \equiv d{\bf x}(\mathcal E)/d\mathcal E$   and  the Lagrange multiplier vector (also called the costate vector) $\boldsymbol{y}_Q(\mathcal E)$. The dynamics of the state and costate vectors satisfy  Hamilton's equations
\begin{equation}
{d{\boldsymbol{x}}(\mathcal E)\over d\mathcal E} = \frac{\partial H_Q}{\partial \boldsymbol{y}_Q}={\bf f},
\label{eq:costate0}
\end{equation}
\begin{equation}
{d{\boldsymbol{y}_Q}(\mathcal E)\over d\mathcal E} = -\frac{\partial H_Q}{\partial \boldsymbol{x}}
.
\label{eq:costate}
\end{equation}
The boundary (or {\it transversality}) conditions for the integration of Eq. (\ref{eq:costate}) are given by
\begin{equation}
\boldsymbol{y}_Q(\mathcal E_0) =\left({\partial\Phi_Q\over\partial{\bf x}}\right)_{\mathcal E=\mathcal E_0}.
\label{eq:bound}\end{equation}

In the cases we will consider, $H_Q$ is affine in $u$, {\it i.e.}, $H_Q(\mathcal E)=\sigma_Q(\mathcal E)u(\mathcal E)+b_Q(\mathcal E)$, where $\sigma_Q$, the {\it switching function}, and the function $b_Q$, are both independent of $u$.  In this case,  Pontryagin’s Principle applies, stating that a {\it necessary} condition for the extremization of $H_Q$ is that $u$ must always lie on the boundary of its domain ${\cal U}$.  This is known as the {\it bang-bang solution}, and means $u$ can only be 1 or 0.  This is easy to understand intuitively since $H_Q$ is maximized with respect to $u$ when
\begin{eqnarray}
u(\mathcal E)=\begin{cases}
    1, & \text{if $\sigma_Q(\mathcal E)>0$},\\
    0, & \text{if $\sigma_Q(\mathcal E)<0$},
  \end{cases}
\label{eq:bound1}
\end{eqnarray}
and minimized with the two inequalities reversed. Note that the function $b_Q$ is irrelevant to the extremization.  There are, however, an infinite number of EOSs satisfying this condition (possibly leading to stair-like $P-\mathcal{E}$ relations with $u(\mathcal E)$ alternating between 0 and 1). For the present problem of determining the {\it sufficient}, and not just the {\it necessary} condition, for optimization, the critical step is to establish the behavior of $\sigma_Q(\mathcal{E})$.  This involves the integrations of Eqs. (\ref{eq:TOV}) and (\ref{eq:costate}), which is carried out in Appendices A-E for relevant cases.

\subsection{Mass Extremization}
Our first aim is to extremize the total mass $M$ of a NS having a specific central energy density $\mathcal{E}_c$
\begin{eqnarray}
    M &=& m(R)=\int_0^{R_{low}}B(\mathcal{E}, r)dr+\int_{R_{low}}^RB(\mathcal E,r)dr=-\int_{\mathcal{E}_{low}}^{\mathcal{E}_{c}} \frac{B(\mathcal{E}, r)u(\mathcal E)}{A(P, \mathcal{E}, m, r)} d\mathcal{E}+M_{low}, 
\label{eq:mass}
\end{eqnarray}
where $R_{low}$ is the radius at the boundary density between the core and a possible low-density region of mass $M_{low}$ in which the EOS is presumed reasonably well-known.  This low-density region includes the neutron star crust and could extend to 1-2$~\mathcal{E}_s$, where $\mathcal{E}_s=150$ MeV is the energy density at the nuclear saturation density $n_s=0.16$ fm$^{-3}$.  The region between the normal core-crust boundary (at density $\mathcal{E}\approx\mathcal{E}_s/2$) and $\mathcal{E}_{low}$ can be approximated with knowledge of the behavior of neutron matter.  In this paper, we utilize the predictions of next-to-next-to-next-to leading order chiral effective field theory (N$^3$LO) \cite{Drischler_2021} up to the density $3n_s/2$, which corresponds to $\mathcal E_{low}=231.4$ MeV fm$^{-3}$ and $P_{low}=8.628$ MeV fm$^{-3}$ .  Correspondingly, $M_{low}=M-m(R_{low})$ is the mass of the entire low density region including the crust, which is described by a representative crustal EOS for $\mathcal{E}<\mathcal{E}_{low}$.
  Note that the central energy density $\mathcal{E}_c$ is taken to be fixed, so that the mass we optimize is not necessarily the neutron star maximum mass $M_{\rm max}$, rather the maximum possible mass for that $\mathcal{E}_c$.  But by varying $\mathcal{E}_c$,  $M_{max}$ can be easily found.  
  
We will consider two general cases.  In the first case, we assume that $P_{low}=M_{low}=0$, so that the spatial extent of the low-density region vanishes and there is a finite energy density $\mathcal{E}_{low}$ at the surface.  This corresponds to a self-bound star without a crust, which would the preferred configuration of a strange quark star for which matter has a lower zero-pressure internal energy than baryonic matter ({\it i.e.}, iron).  The second case corresponds to a normal neutron star with a crust, for which $P_{low}>0$ and $M_{low}>0$.  We will refer to these two cases as the self-bound and normal NS cases, respectively.   

The independent variable is chosen to be $\mathcal{E}$. The state variable ${\bf x}=[P,m,r]^T$ contains the dependent variables, and the evolution of the system is characterized by ${\bf f}=d{\bf x}/d\mathcal{E}$. We see that $\Phi_M=M_{low}$, $\phi_M=-B/A$ and $b_M=0$.

As Rhoades and Ruffini \cite{Rhoades1974} noted, the Hamiltonian $H_M=\sigma_Mu$ is a linear function of $u$, so Pontryagin’s Principle states a necessary condition for extremization is the {\it bang-bang} solution. The behavior of $u(\mathcal E)$ depends on the sign of $\sigma_M(\mathcal E)$ as previously discussed.  The evaluations of $\sigma_M(\mathcal E)$ are carried out in Appendix A, with results  shown in Fig. \ref{fig:switch}.  As Fig. \ref{fig:switch} shows, for both self-bound and normal NSs, $\sigma_M(\mathcal E)>0$ everywhere in the region $\mathcal{E}_{low}\le\mathcal{E}\le\mathcal{E}_c$, so the sufficient condition for maximization (minimization) is simply that $u=1~(0)$ in this entire region.
The maximization condition is the same  as conjectured without proof by Ref. \cite{Rhoades1974}, but the concerns of Hartle \cite{Hartle1978} are now addressed.

Note that the results of Ref. \cite{Rhoades1974} are now generalized in that the maximum mass for any $\mathcal E_c\ge\mathcal E_{low}$ is determined.  Varying $\mathcal E_c$ then allows the determination of $M_{max}$.  In addition, the minimum mass for any $\mathcal E_c>\mathcal E_{low}$ is, trivially, $M_{low}$, since $u=0$ in the star's interior 
(although this mass is known to be dynamically unstable and is not the actual neutron star minimum mass). 

\subsection{Radius Extremization}
We now consider the related problem of radius extremization,
where we seek the maximum and minimum radii for a given $\mathcal{E}_c$ (or, equivalently, mass $M$). One can write
\begin{equation}R=\int_0^{R_{low}}dr+\int_{R_{low}}^Rdr=-\int_{\mathcal{E}_{low}}^{\mathcal{E}_c}{u(\mathcal E)\over A(P,\mathcal E,m,r)}d\mathcal{E}+\Delta R,
\label{eq:radius}\end{equation}
where $\Delta R=R-R_{low}$.  One observes that ${\bf x}$ and ${\bf f}$ are the same as for the mass extremization, $\Phi_R=\Delta R$, $\phi_R=-1/A$, and $b_R=0$. Importantly, the Hamiltonian $H_R$ remains linear.  The integrations for the costate vector ${\bf y}_R$ and the computation of the switching function $\sigma_R$ are discussed in Appendix B.  As for $\sigma_M$, $\sigma_R$ is positive throughout the region $\mathcal{E}_{low}\le\mathcal{E}\le\mathcal{E}_c$, for both the self-bound and normal NS cases, as shown in Fig. \ref{fig:switch}.  The $M$-$R$ curves thus define the maximum possible radius for a given mass for both cases. 

Determination of the minimum radius for a given $\mathcal{E}_c$ or $M$ is more complicated, and, as shown in Appendix B, involves the addition of a first order phase transition between $\mathcal E_{low}$ and a certain value $\mathcal E_k$ whose value is set by the requirement that the configuration support a mass at least as massive as $M_{obs}\simeq2M_\odot$, the most massive, well-measured, pulsar.  In the region $\mathcal E_k<\mathcal E<\mathcal E_c$, one has the {\it bang-bang} solution with $u=1$.

\begin{figure}
    \centering
\includegraphics[width=0.49\linewidth]{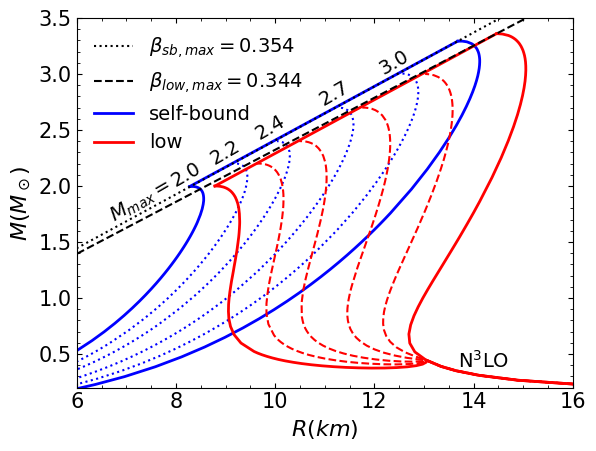}
\includegraphics[width=0.49\linewidth]{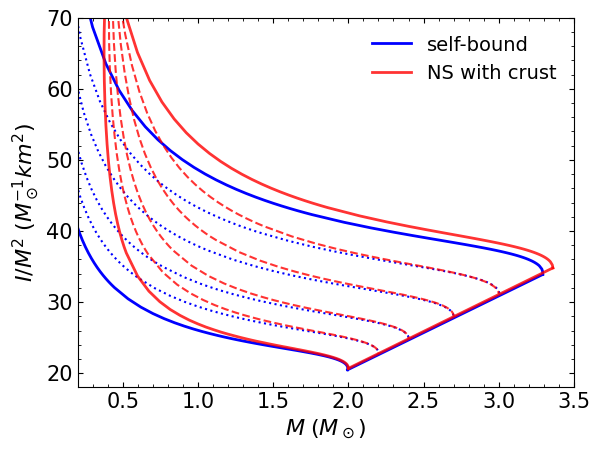}
\caption{Left panel: Mass and radius bounds of self-bound stars (solid blue curves) and stars with a low-density outer region ($n_B<n_{low}=0.24$  fm$^{-3}$) with a known EOS (solid red lines).   The right-hand blue (red) maximum radius bound assumes $\mathcal{E}_0=0.225~(0.232)$ GeV fm$^{-3}$ and $P_0=0~(8.8)$ MeV fm$^{-3}$.  The left-hand blue (red) minimum radius bound assumes $\mathcal{E}_0=0.46~(\mathcal{E}_t=0.46)$ GeV fm$^{-3}$.  Blue dashed (red dotted) intermediate $M$-$R$ curves show bounds imposed by assuming $\mathcal{E}_0~(\mathcal{E}_t)$ values yielding the indicated constraints on $M_{max}$. Right panel: Similar to the left panel, but for moment of inertia and mass bounds. Note that it is plotted as $I/M^2$ vs $M$ for better presentation.}
\label{fig:boundary}
\end{figure}

Fig. \ref{fig:boundary} shows the boundary defined by the maximum and minimum radii for the self-bound case.  We chose $M=M_{max}=2M_\odot$, a realistic estimate for the observational lower bound. This corresponds in the self-bound case to $\mathcal{E}_k\simeq600$ MeV fm$^{-3}$ and $\mathcal{E}_{c,max}\simeq1820$ MeV fm$^{-3}$.     Note that $P=0$ for $\mathcal{E}<\mathcal{E}_{t}$.  Lattimer \& Prakash \cite{Lattimer2011} first established that $\mathcal{E}_{c,max}/\mathcal E_k=3.034$ and that the maximum possible compactness $\beta_{max}=GM_{max}/(R_{max}c^2)=0.3541=1/2.824$, where $R_{max}$ is the radius of the maximum mass star, regardless of the value of $M_{max}$. 

\begin{figure}
    \centering
\includegraphics[width=0.49\linewidth]{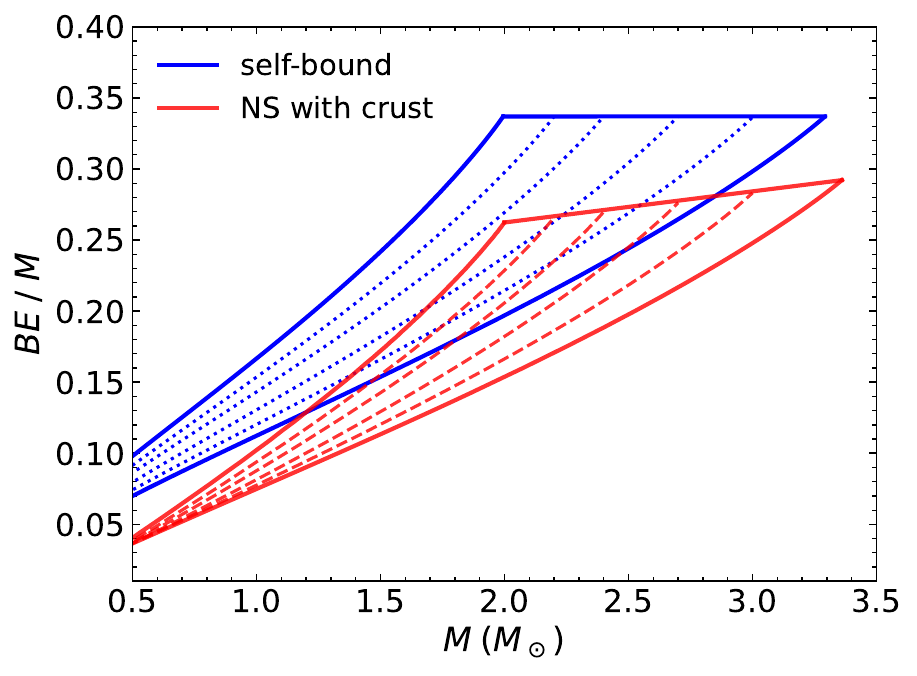}
\includegraphics[width=0.49\linewidth]{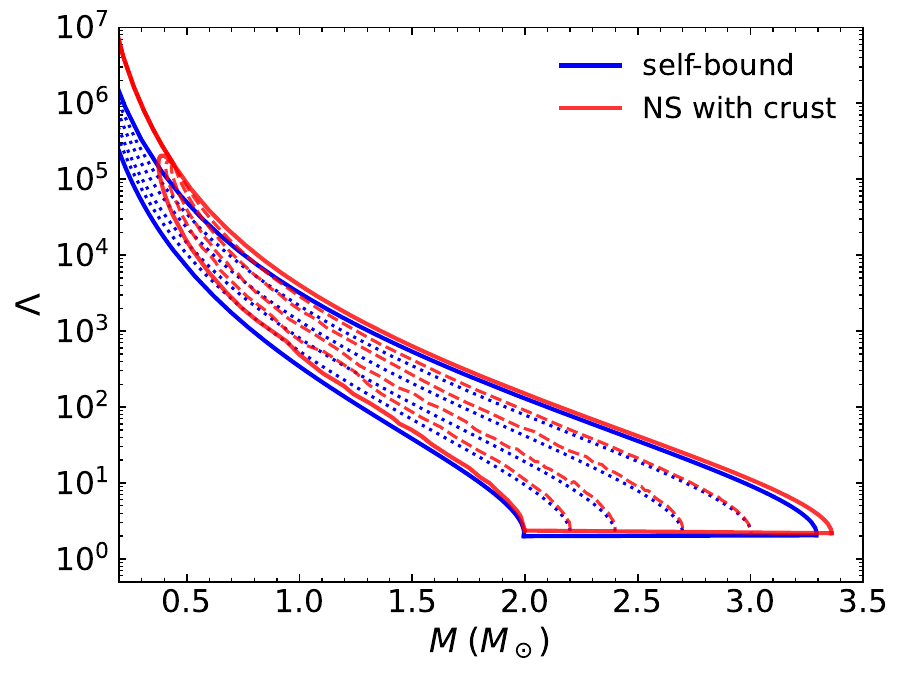}
\caption{Similar to Fig.~\ref{fig:boundary}, but for binding energy and dimensionless tidal deformability.}
\label{fig:BELboundary}
\end{figure}


The radius bounds for the case of normal NSs follow the same logic as for self-bound stars, with results shown in Fig. \ref{fig:boundary}.  Both minimum and maximum radius bounds are larger at every mass in the normal NS case.  For the adopted properties of the low-density region, including the crust, the maximum compactness is reduced to $\beta_{max}=GM_{max}/(R_{max}c^2)\simeq0.344=1/2.907$.
It is observed, for a normal $1.4M_\odot$ star, that $9.2{~\rm km}\le R_{1.4}<13.5{~\rm km}$.

Results are not very sensitive to the choice of the low-density EOS, with both low- and high-radius bounds for $1.4M_\odot$ stars varying by about 0.3 km between the $\pm1\sigma$ N$^3$LO uncertainty limits.  
We observe that the lower limit to $M_{max}$, set by the largest accurately-measured pulsar mass $M_{obs}$, essentially determines the minimum radius boundary.  On the other hand, the maximum radius boundary is not set by any observational upper bound to the neutron star maximum mass, $M_{upper}$, but is rather set by the properties of the low density region, most importantly the upper limit to $P_{low}$. This results in a theoretical upper limit to neutron star radii of order 14--15 km, as seen in Fig. \ref{fig:boundary}. But as noted by Ref. \cite{Lattimer2012}, it is clear from this figure that even a single extremely precise simultaneous measurement of both $M$ and $R$ would automatically determine $M_{upper}$, which would equal the value of $M_{max}$ for the relevant normal case ($u=1$) $M$-$R$ curve passing through that point. 

Our results also impact the minimum spin period for neutron stars.  Koranda, Stergioulas and Friedman \cite{Koranda1997} argued that the self-bound {\it bang-bang} solution minimizes the spin period in general relativity.  This conjecture is based on the conjecture of Rhoades and Ruffini \cite{Rhoades1974}.  Since we have established that this conjecture is valid, it can now be confirmed that the {\it bang-bang} solution for the self-bound case determines the causally-limited minimum spin period.  Since the upper bounds of radii of normal NSs are larger than for self-bound stars, the limiting spin periods are threfore larger.  Glendenning  \cite{Glendenning1992} first proposed the scaling \begin{equation}
P_{min}\propto\left({M_{max}\over M_\odot}\right)^{-1/2}\left({R_{max}\over{\rm km}}\right)^{3/2},
\label{eq:rot}\end{equation}
from phenomenological studies. In this formula,  $M_{max}$ and $R_{max}$ refer to the non-rotating maximum mass and radius of the non-rotating maximum mass star, respectively.  Refs. \cite{Koranda1997,Haensel2009} provided theoretical justification for the scalings of Eq. (\ref{eq:rot}), which are valid for both Newtonian and general relativistic gravity.  Ref. \cite{Lattimer2011} showed that the self-bound {\it bang-bang} solution gives the proportionality constant in Eq. (\ref{eq:rot}) as 0.0234 ms, and that this relation is equivalent to $P_{min}=0.25(M_{max}/M_\odot)$ ms.
This constant is slightly modified in the case of normal NSs, and depends on the properties of the low-density region.

\subsection*{Other Structural Properties}
It is straightforward to extend results to other neutron star properties, such as moments of inertia, binding energies and tidal deformabilities.  The procedures are outlined in  Appendices C-E.  In the case of the moment of inertia, discussed in Appendix C, two additional  state (dependent) variable {\bf x} components appear, each satisfying evolution equations for ${\bf f}=d{\bf x}/d\mathcal E$ and introducing two new costate vector ${\bf y}_I$ components.  The Hamiltonian $H_I$ remains linear in $u$, and it is shown in Appendix C that $\sigma_I>0$ in both the self-bound and the normal NS cases, so the conditions for extremizing $I$ for a given mass $M$ remain identical to the conditions for extremizations of $R$.
The bounds for $I$ as a function of $M$ are shown in Fig. \ref{fig:boundary}, where it is observed, for a normal $1.4M_\odot$ star, that $47.9 M_\odot{~\rm km}^2\le I_{1.4}<91.8 M_\odot{~\rm km}^2$.

The case of the binding energy, defined by
\begin{equation}
    {\rm BE}={\cal N}m_bc^2-M,
    \end{equation}
    where ${\cal N}$ is the total baryon number interior to radius $r$, is discussed in Appendix D.  
As shown in Fig. \ref{fig:switch1}, one finds that $\sigma_{BE}<0$ throughout the stellar core, in contrast to the mass, radius and moment of inertia cases.  Therefore, Pontryagin's Principle implies that the {\it bang-bang} solution with $u=1$ gives the necessary and sufficient conditions for the minimization of the binding energy for a given mass, not the maximization.  Correspondingly, the {\it bang-bang} solution giving the minimization of the radius maximizes the binding energy for a given $\mathcal E_c$ or $M$.  These boundaries are shown in Fig. \ref{fig:BELboundary}, where it is observed, for a normal $1.4M_\odot$ star, that $0.106\le(BE/M)_{1.4}<0.157$.

The case of the tidal deformability differs from the other cases considered because there is no analytic formulation for the running payoff $\phi_\Lambda=d\Lambda/d\mathcal E$.  The dimensionless tidal deformability is instead expressed by \cite{Hinderer2010,Postnikov2010}
\begin{equation}
\Lambda={16\over15}(1-2\beta)^2{2(1-\beta)-w_R(1-2\beta)\over{\cal R}(\beta)+w_R{\cal S}(\beta)},
\label{eq:lambda}\end{equation}
where ${\cal R}(\beta)$ and ${\cal S}(\beta)$ are given by Eq. (\ref{eq:calr}) in Appendix E.
$w$ is an auxillary function, calculated from the differential equation $dw/dr$ given by Eq. (\ref{eq:wp}) in Appendix E that has to be integrated together with the TOV structure equations.  $w_R=w(R)$ is its surface value.  
We therefore consider that extremization of $\Lambda$ is equivalent to extremization of $w_R$, which can be expressed as
\begin{equation}
    w_R=\int_0^{R_{low}}{dw\over dr}dr+\int_{R_{low}}^R{dw\over dr}+2+\Delta_w=-\int_{\mathcal E_{low}}^{\mathcal E_c}{dw\over dr}{u\over A}d\mathcal E+\Phi_w,
\label{eq:wr}\end{equation}
where $\Delta_w$ is a correction term (see Appendix E) in the event there is a first-order phase transition at the star's surface, as occurs for a self-bound star.  It is important to note from Eq. (\ref{eq:lambda}) that $\Lambda$ is a decreasing function of $w_R$.  In the case of a normal NS, $\Delta_w=0$ unless there is an additional first-order phase transition in the star's interior (which does not occur if $u=1$ throughout the interior).
We identify a pseudo-running payoff function $\phi_w=dw/d\mathcal E=(dw/dr)u/A$, with the same associated state variable ${\bf x}=[P,m,r,w]^T$ as in the mass and radius extremizations. As seen in Appendix E, $\phi_w$ is affine rather than linear in $u$, but Pontryagin's Principle remains applicable to the extremization of $w$.  We show in Appendix E that the {\it bang-bang} solution corresponding to the maximization (minimization) of the radius gives, in this case, the minimization (maximization) of $w_R$, and the maximization (minimization) of the tidal deformability, for a given $\mathcal E_c$ or $M$ for both the self-bound and normal NS cases.  This transpires since $\Lambda$ and $w_R$ are inversely related.  The bounds of $\Lambda$ as a function of $M$ are shown in Fig. \ref{fig:BELboundary}, where one observes, for a normal $1.4M_\odot$ star, that $82.4\le\Lambda_{1.4}<883$.

\section{Discussion}
In this paper, we have shown that the fundamental constraints of causality and thermodynamic stability set upper and lower limits for the global NS structural quantities $R, I$, BE, and $\Lambda$ as functions of $M$.  We now discuss the consequences of these fundamental bounds.  
\subsection{Implications for Observational Inferences of Masses and Radii}

\begin{figure}[t]
    \centering
\includegraphics[width=0.8\linewidth]{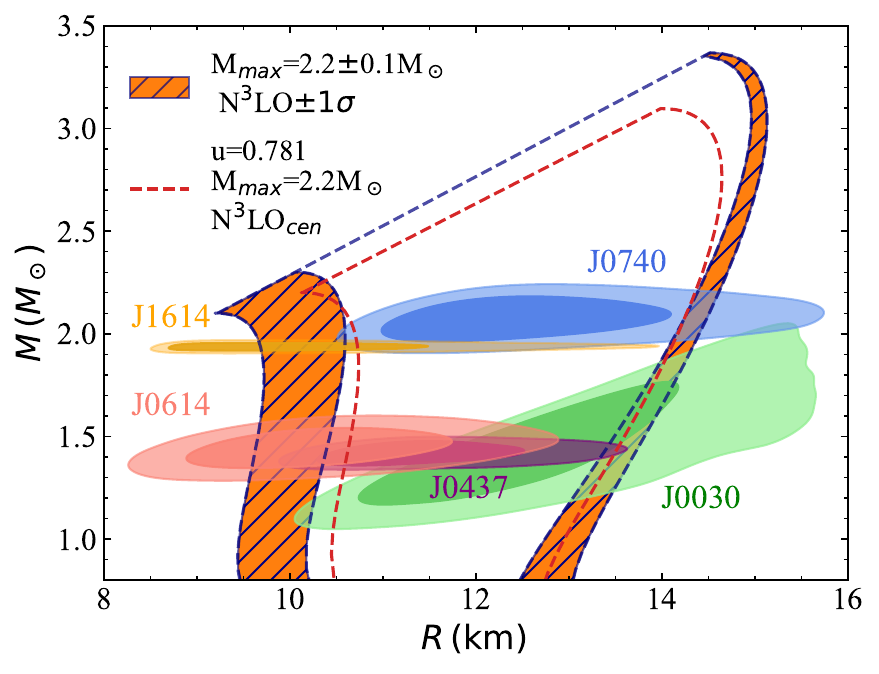}
    \caption{The different colored regions represent the 68\% (lighter) and 95\% (darker) confidence bounds inferred for 5 NICER X-ray sources studied by the Amsterdam group: PSR J0740+6620 (J0740, blue, \citet{Salmi2024}), 
 PSR J1614-2230 (J1614, gold, \citet{mauviard2026}), PSR J0030+0451 (J0030, green, \citet{Kini:2026rjx}),
PSR J0614-3329 (J0614, salmon, \citet{Mauviard_2025}) and
J0437-4715 (J0437, violet, \citet{stammler2026}).  The hatched orange bands represent the 68\% confidence minimum and maximum radius bounds for normal NSs assuming the EOS in the low-density region is given by the N3LO $\pm1\sigma$ \cite{Drischler_2021} results and that the minimum value of $M_{max}$ is $M_{lower}=2.2\pm0.1M_\odot$.  Red-dashed bounds indicate greater restrictions on the allowed $M$-$R$ space resulting from an effective upper limit to sound speed ($u\le0.781$) from transport theory \cite{Hippert2025}, assuming the central N3LO EOS for $\mathcal E<\mathcal E_{low}$ and $M_{max}=2.2M_\odot$.
}
    \label{fig:xray}
\end{figure}

 The bounds we have determined have a direct application to the posterior mass-radius confidence regions inferred from radio, X-ray and gravitational-wave observations.  Often, those confidence regions extend beyond these bounds.  As an example, consider phase resolved spectroscopy of the X-ray light curves of rapidly rotating millisecond pulsars due to inhomogeneities in their surface emissions.  The repeating observed light curve is compared to models incorporating a variety of numbers, shapes and sizes of hot and cold emission regions, taking into account special and general relativistic beaming, the surface gravity, and the composition and inferred surface magnetic fields. NICER mission's primary goal was to measure neutron star radii with this technique.  Up to now, about a half-dozen sources have been studied.  Fig. \ref{fig:xray} summarizes the 68\% and 95\% confidence bounds inferred for 5 NICER sources by the Amsterdam group \cite{Salmi2024, Mauviard_2025, mauviard2026, Kini:2026rjx, stammler2026}.

These $M$-$R$ uncertainty regions are compared to minimum and maximum radius bounds determined in this paper for normal NSs in Fig. \ref{fig:xray}.  The widths shown for these bounds take into account uncertainties in the EOS of the low-density region, assumed to be given by the N3LO \cite{Drischler_2021} results with their stated $\pm1\sigma$ uncertainties coupled with an assumed lower limit to the NS maximum mass $M_{lower}=2.2\pm0.1M_\odot$.  The uncertainty of the low-density region dominates the uncertainty of the maximum radius bound, while uncertainty in $M_{lower}$ dominates the uncertainty in the minimum radius bound.
Four of the five sources have posterior confidence regions that extend beyond the minimum and maximum radius bounds.  

It is important to note that the Bayesian hot spot model analysis of the Amsterdam group assumes a uniform radius prior in the range 4.5 km$<R<16$ km, which clearly extends beyond our radius bounds.  While one can estimate the changes in mean radii by applying the radius bounds to the posterior confidence regions, it would instead be better to adopt a model Bayesian radius prior consistent with the bounds.  It is conceivable that the favored hot spot model(s) could significantly change when these fundamental bounds are taken into account.  Such calculations are planned in collaboration with the Amsterdam group.

It has been pointed out that there might exist an upper bound on the speed of sound $u\le0.781$ which could be valid for all known
systems described by relativistic transient hydrodynamics in which certain ratios of hydrodynamic
transport coefficients can be computed from first principles \cite{Hippert2025}.  Should such an upper limit to the sound speed of dense matter exist, the $\it bang-bang$ solutions are consequently modified, resulting in more severe restrictions on stellar structure.  We show the resulting greater restrictions on the permitted mass-radius region in Fig. \ref{fig:xray}.  The allowed radius range for $1.4M_\odot$ stars is reduced to $10.6{~\rm km}\le R_{1.4}^{u=0.781}<13.5{~\rm km}$, with the largest restriction being a significant increase to the radius lower bound.   Modified ranges with the left-hand bound $M_{max}=2.2M_\odot$ for $I$, BE, and $\Lambda$ become $60.3M_\odot{~\rm km}^2\le I_{1.4}^{u=0.781}<91.1M_\odot{~\rm km}^2$, $0.102\le (BE/M)_{1.4}^{u=0.781}<0.132$, $210\le \Lambda_{1.4}^{u=0.781}<854$.

\subsection{Consistency With pQCD}
It has recently been discussed that high-density constraints from perturbative QCD (pQCD) \cite{Gorda2018, Gorda2021, Komoltsev2022} could impact the dense matter EOS at densities smaller than the central densities of maximum mass NSs, even pQCD calculations themselves are valid only above at least $40n_s$, In this context, it is useful to consider the EOS in terms of the baryon chemical potential $\mu$ and number density $n$.  The results from pQCD at the smallest chemical potential where they are estimated to be valid to the same accuracy as N3LO uncertainties at $2n_s$,  $\mu_H=2.6$ GeV \cite{Gorda2021}, are claimed to be 6.14 fm$^{-3}<n_H<6.87$ fm$^{-3}$ and 2.334 GeV fm$^{-3}<P_H<4.284$ GeV fm$^{-3}$.  The maximal {\it bang-bang} solution has $u=d\ln\mu/d\ln n=1$, and, as first shown by Ref. \cite{Lattimer2011}, the chemical potential of the maximum mass NS is $\mu_{TOV}=2.093$ GeV, well below $\mu_H$.  The pQCD constraint stems from the thermodynamic requirement
\begin{equation}
    P_H-P_L=\int_{\mu_L}^{\mu_H}nd\mu.
\label{eq:muconstraint}
\end{equation}
The pressure and chemical potential at the density $n_L=n_{low}=0.24$ fm$^{-3}$ for the central N3LO track is $P_L=0.009$ GeV fm$^{-3}$ and $\mu_L=1.004$ GeV fm$^{-3}$.
Assuming $u=1$, the density and pressure extrapolated to $\mu_H=2.6$ GeV are 
\begin{equation}n(\mu_H)=n_L{\mu_H\over \mu_L}\simeq0.622{\rm~fm}^{-3},\qquad P(\mu_H)=P_L+{n_L\over2\mu_L}\left(\mu_H^2-\mu_L^2\right)\simeq1.691{\rm~GeV~fm}^{-3}.
\label{eq:npqcd}\end{equation}
This baryon density is about 10 times smaller than, and this pressure less than half of, the central pQCD target values $n_H=6.417$ fm$^{-3}$ and $P_H=3.823$ GeV fm$^{-3}$, respectively, and it would appear at first glance that the pQCD conditions cannot be achieved with an EOS with $u=1$.  However, as shown in Appendix F, the target values could be reached if there was a first-order phase transition density at a critical chemical potential in the range 2.2843 GeV$>\mu_c>1.943$ GeV fm$^{-3}$.  A NS with a phase transition with a central chemical potential smaller than $\mu_{TOV}$ would be dynamically unstable and collapse to a black hole,  Only if the first-order phase transition is reached at values smaller than could be achieved in NSs (i.e., $\mu_{TOV}$) would the {\it bang-bang} solution become inconsistent with pQCD. 
But even in the most-incompatible case for which $\mu_c=2.2843$ GeV, $\mu_c$ is so close to $\mu_{TOV}=2.093$ GeV that the consequent reduction in $M_{max}$ due to onset of a first-order phase transition
is negligible (see Appendix F for details).  We conclude that pQCD constraints are largely irrelevant to our results.

\subsection{Extension to Alternative Gravity Theories and Dark-Matter Admixed Stars}

There is a wide range of alternative gravity theories that have been proposed.  In selected cases, the structural equations can be written in forms similar to those for general relativity, with the Hamiltonians and evolutions proportional to $u$.  In those cases, our optimization conditions remain unchanged.  But a large number of alternative gravity theories cannot be so simply expressed.  It remains for future work to deduce the correct optimization conditions for those cases.  

However, a special case of an alternative gravity theory which remains linear in $u$ is Newtonian Gravity.  Despite the fact this theory is not realistic for the description of neutron stars, it is of interest to consider this case.  It is not generally acknowledged that a maximum mass exists in Newtonian gravity, and it is often thought that the existence of the metric term $(1-2Gm/(rc^2))^{-1}$ in  Eq. (\ref{eq:TOV}) is responsible for the existence of a maximum mass in general relativity but not in the Newtonian case.  However, because the Newtonian hydrostatic equilibrium equations are simplifications of the relativistic TOV equations, it trivially follows from the general relativistic situation that a maximum mass also should exist in Newtonian Gravity.  There should also exist minimum and maximum radii, as well as other structural quantities, for a given mass, all given by bang-bang solutions.   

The maximum mass and maximum radius case is shown in Fig. \ref{fig:Newt} for the same parameters as in Fig. \ref{fig:boundary}.  The same considerations as in the relativistic case apply for the minimum radius case, and we also display those results in Fig. \ref{fig:Newt}, again assuming the minimum maximum mass is $2M_\odot$.  The maximum mass and compactness in the Newtonian case are dramatically larger than in the relativistic case, being 13.89 and 6.89 times larger, respectively, irrespective of the value of the assumed value of the surface energy density $\mathcal{E}_0$ due to scaling.  For the same parameters used in the relativistic case, one finds, in the Newtonian case, $M_{max}=46.47M_\odot$  and $\beta_{max}=2.434$.
Although the Newtonian case is not physically realistic, these results show that the concept of maximum mass is neither due to nor restricted to general relativity. 

The ramifications for dark-matter admixed neutron stars can also be investigated with similar considerations as for normal NSs.  In this case, parallel TOV structure equations for normal and dark matter apply, as discussed in Appendix G.  For a dark matter EOS restricted by causality and thermodynamic stability, or for mirror dark matter, one thus finds extremization occurs with identical {\it bang-bang} solutions for both normal and dark matter, with both normal and dark matter sound speeds of $c$.  In the case in which the dark matter EOS is fixed, for example to fermions or bosons with self-repulsion, the same {\it bang-bang} solution for normal matter still applies.

\section{Conclusion and Outlook}
In this paper we have confirmed that the necessary condition for maximization of the mass established by Rhoades \& Ruffini \cite{Rhoades1974} is, in fact, also the sufficient condition.  Moreover, the same solution, the {\it bang-bang} solution with $u=1$, also maximizes the radius for a given central energy density, or, equivalently, mass.  We have considered both self-bound configurations with finite surface energy densities as well as normal neutron stars with fixed crustal and low-density EOSs.  We also showed the minimum radius for a given central energy density or mass is determined by an EOS with a first-order phase transition at the low-density boundary $\mathcal E_{low}$ extending into the interior to $\mathcal E_k$, and then $u=1$ to the center.  The value of $\mathcal E_k$ is set by the requirement that $m_{max}$ exceeds a lower limit, $M_{obs}$, determined by the highest well-measured pulsar mass.  We extended these concepts to find the maxima and minima of the NS moment of inertia, binding energy and tidal deformability for given NS masses.

We considered the consequences for the interpretation of astronomical observations of masses and radii from X-rays, gravitational waves, and pulsars.  We showed that the $M$-$R$ posteriors of these observations often violate causal bounds, suggesting that the models used for the interpretation of astronomical data should be reformulated to include causal bounds on $M$ and $R$ as priors.  We also found that the conditions we extremizations are thermodynamically consistent with predictions of pQCD, with relatively insignificant modifications.  We extended the analysis to alternative gravity theories and admixed dark matter NSs.  In particular, Newtonian gravity stars are shown to have maximum masses and radii extrema analogous to general relativistic stars, but with much larger values.

\begin{acknowledgments}
We acknowledge funding from the US Department of Energy under Grant DE-FG02-87ER40317. Discussion with Ronghao Li, Zidu Lin, Shuzhe Shi and Sophia Han are very much appreciated.
\end{acknowledgments}

\section*{Data Availability}
The numerical data supporting the findings of this study can be reproduced directly from the equations and parameters provided in the article, and are also available from the corresponding author upon reasonable request.

\appendix

\section{Mass Optimization}

Our presentation largely follows that of Rhoades \& Ruffini \cite{Rhoades1974}.  For the optimization of the mass, we aim to find the maximum of the functional $Q_M$ for fixed $\mathcal{E}_c$ and $\mathcal{E}_{low}$. The corresponding functionals $\Phi_M$ and $\phi_M$ are
\begin{equation}
    \Phi_M
=M_{low},\qquad\phi_M=-dm/d\mathcal{E}=-uB/A,
\end{equation}
with $t=\mathcal{E}$.  The state variable vector is $\boldsymbol{x} = [P, m, r]^T$, the control variable is $u=c_s^2/c^2$, and the evolution of the system is
\begin{equation}
f(\boldsymbol{x},u) = \begin{cases}
    dP/d\mathcal{E}=u,\\
    dm/d\mathcal{E}=Bu/A,\\
    dr/d\mathcal{E}=u/A.
  \end{cases}
\label{eq:evol}\end{equation}
According to  Pontryagin’s Principle, to maximize $M$, the optimal control $u(\mathcal E)$ must, at every point along the trajectory $\mathcal{E}$, maximize the Hamiltonian constructed as 
\begin{equation}
    H_M ={\bf y}_M\cdot{\bf f}+\phi_M=
    \left[y_{M,P}+\left(y_{M,m}-1\right) \frac{B}{A}+y_{M,r}\frac{1}{A}\right]u \equiv\sigma_M u,
\label{eq:switch}\end{equation}
which defines the switching function $\sigma_M$. The components of the costate vector ${\bf y}_M=[y_{M,P},y_{M,m},y_{M,r}]^T$ satisfy
\begin{eqnarray}
    \frac{dy_{M,P}}{d\mathcal{E}} &=&-\frac{\partial H_M}{\partial P}=-\bigg[\left(y_{M,m}-1\right)B+y_{M,r}\bigg]{\partial\over\partial P}{1\over A}u, \nonumber\\
    \frac{dy_{M,m}}{d\mathcal{E}} &=&-\frac{\partial H_M}{\partial m}=-\bigg[\left(y_{M,m}-1\right)B+y_{M,r}\bigg]\frac{\partial}{\partial m}\frac{1}{A}u, \nonumber\\
    \frac{dy_{M,r}}{d\mathcal{E}} &=&-\frac{\partial H_M}{\partial r}=-\left[\left(y_{M,m}-1\right)\frac{\partial}{\partial r}\frac{B}{A}+y_{M,r}\frac{\partial}{\partial r}\frac{1}{A}\right]u, \label{eq:costate_m}
\end{eqnarray}
where the required derivatives are 
\begin{eqnarray}
\frac{\partial}{\partial P}\frac{1}{A}&=&\frac{G}{A^2r\bar rc^2}\left[mc^2+4\pi r^3(\mathcal{E}+P)\right], 
\qquad\frac{\partial}{\partial m}\frac{1}{A}=\frac{G}{A^2\bar r^2c^2}(\mathcal{E}+P)\left(1+{G\over c^4}8\pi r^2P\right)\nonumber\\   \frac{\partial}{\partial r}\frac{1}{A}&=&-\frac{2G}{A^2r^2\bar r^2c^2}(\mathcal{E}+P)\left[m\bar r-2\pi r^3P\left(r-{4Gm\over c^2}\right)\right],
\qquad     \frac{\partial}{\partial r}\frac{B}{A}=\frac{8\pi r\mathcal{E}}{Ac^2}+B\frac{\partial}{\partial r}\frac{1}{A},\label{eq:derivatives}
\end{eqnarray}
with
\begin{equation}
\bar r=rc^2-2Gm
\end{equation}

The boundary (transversality) condition for $\boldsymbol{y}_Q$ is generally given as
$\boldsymbol{y}_Q^{T}(\mathcal{E}_0) = {\partial\Phi_Q / \partial{\bf x}}\big|_{\mathcal{E}=\mathcal{E}_0}$.  Assuming the low-density region contains a relatively small fraction of the total mass, and $P<<\mathcal{E}$ in the low-density region, the TOV structure equations imply \cite{Link1999}
    \begin{equation}
M_{low}=\int_{P_{low}}^0{dm\over dP}dP \simeq{4\pi\over G}\int_0^{P_{low}}{r^3\bar r\over mc^2+4\pi r^3P}dP\simeq{Rc^2-2GM\over G}\ln\left(1+{4\pi R^3P_{low}\over Mc^2}\right).
\label{eq:mcrust}    \end{equation}
    The transversality conditions, for the normal NS case to lowest order in the log term, become
    \begin{eqnarray}
    {\bf y}_M(\mathcal{E}_{low})&=&\left({\partial M_{low}\over\partial{\bf x}}\right)_{\mathcal{E}_{low}}={4\pi R^4\over G(M+4\pi R^3P_{low}/c^2)}\times\nonumber\\
    &&\left[1-2\beta,~-{P_{low}\over M}\left(1+{8\pi GR^2P_{low}\over c^4}\right),~{4P_{low}\over R}\left(1-{3\beta\over2}+{\pi R^3P_{low}\over Mc^2}\right)\right],
\label{eq:ymcrust}
\end{eqnarray}
where the compactness is $\beta=GM/(Rc^2)$.  In the self-bound case, ${\bf y}_M(\mathcal E_{low})=[0,0,0]^T$
.
Substituting Eqs.~(\ref{eq:costate_m}) and (\ref{eq:derivatives}) into the total derivative of $\sigma_M$, one obtains the evolution equation
\begin{equation}
    \frac{d\sigma_M}{d\mathcal{E}}=\frac{\partial\sigma_M}{\partial\mathcal{E}}=\frac{4\pi r^2P(y_{M,m}-1)-y_{M,r}}{A(P+\mathcal{E})}.
\label{eq:dsigmaM}\end{equation}

\begin{figure}
    \centering    \vspace*{-.1cm}
\hspace*{-2.7cm}\includegraphics[width=0.65\linewidth,angle=180]{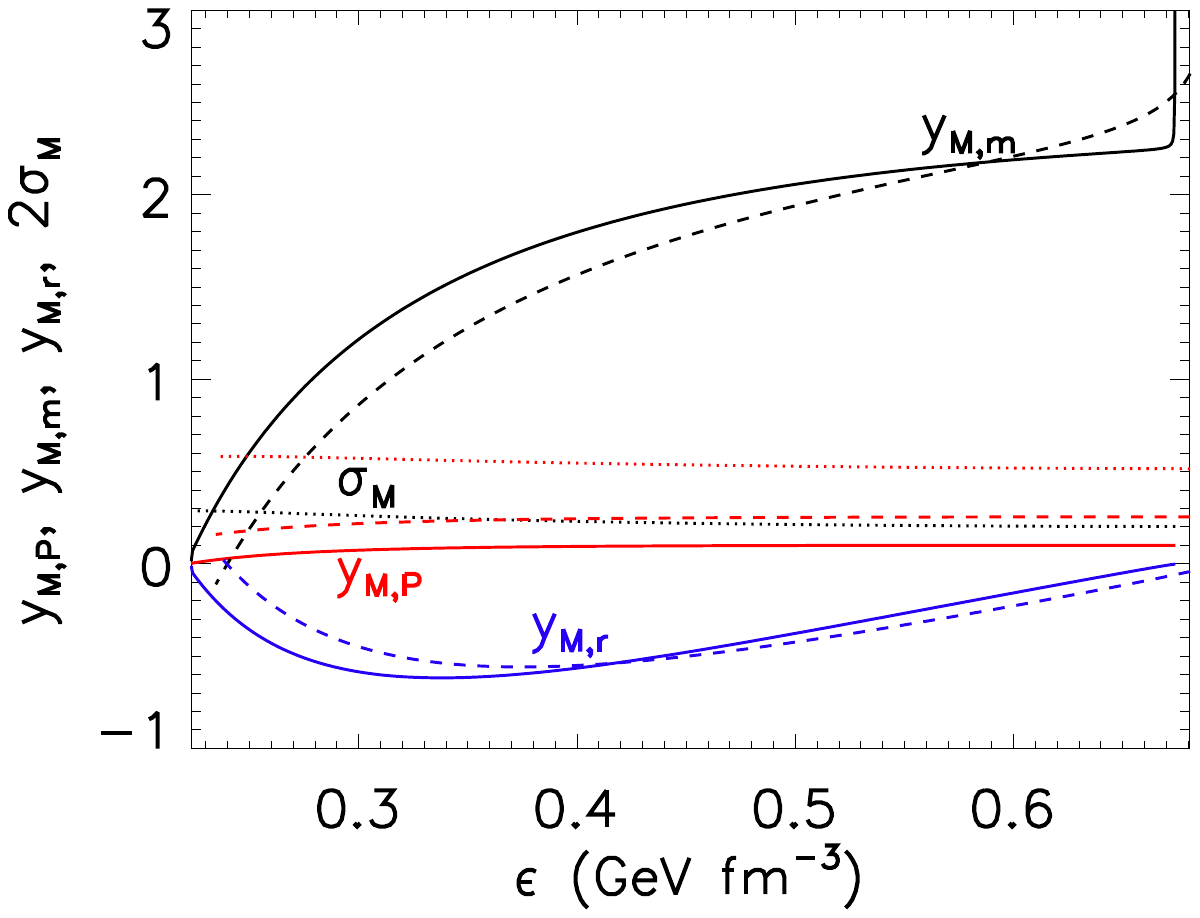}
\hspace*{-2.75cm}\includegraphics[width=0.65\linewidth,angle=180]{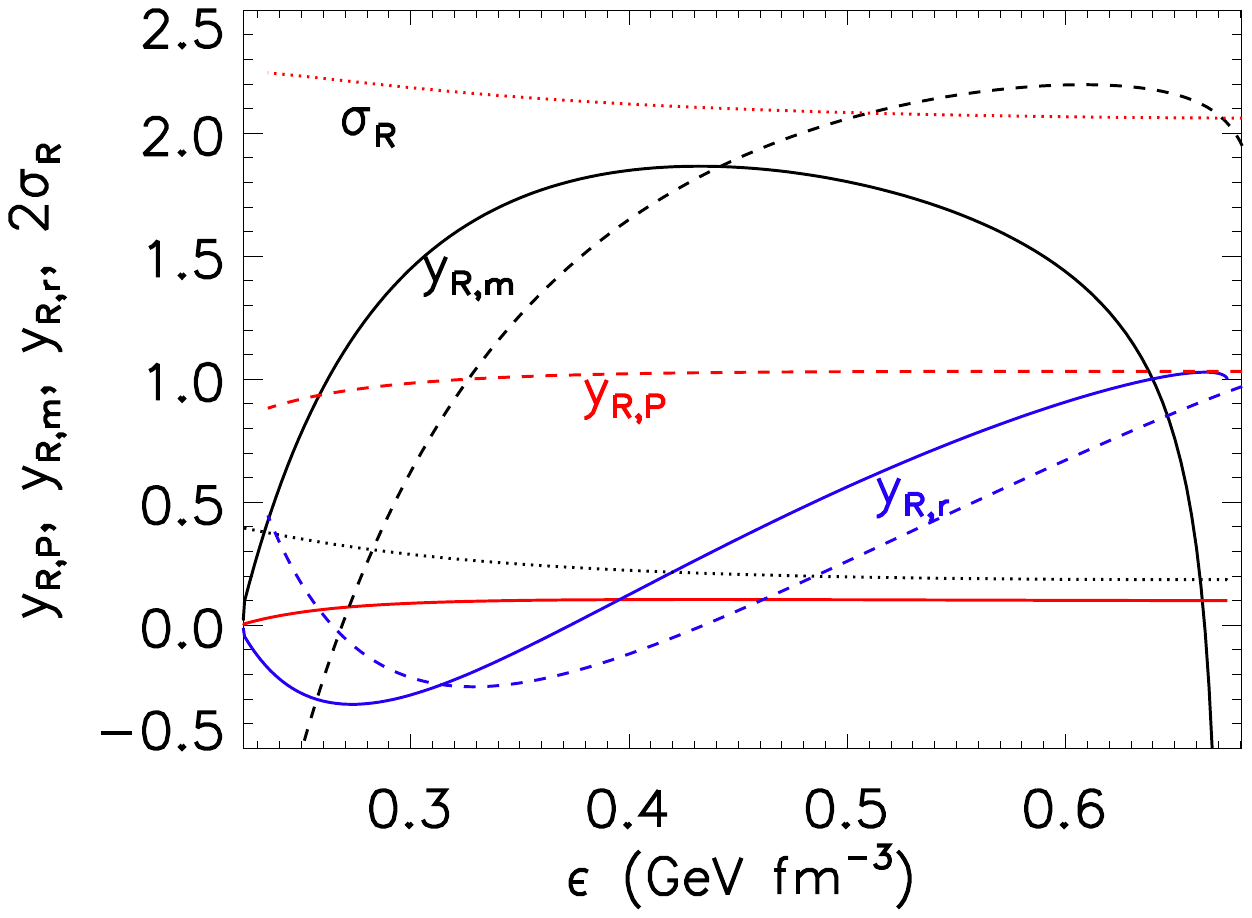}
\hspace*{-2cm}
\vspace*{-1cm}
\caption{Costate vector components for maximum mass (left panel) and maximum radius (right panel) cases.  Solid (dashed) curves are for self-bound stars (stars having a low-density region with a known EOS). Switching functions for the self-bound stars (black dotted) and normal NSs (red dotted) are also shown.  These functions are not defined in the low-density region $\mathcal{E}<\mathcal{E}_{low}$ in the case of normal NSs.} 
\label{fig:switch}
\end{figure}

According to Mangasarian \cite{Mangasarian1966} sufficiency is proven for the maximum mass case if first, both $\phi$ and ${\bf f}$ are convex, and second, if all components of {\bf y} are positive.  In case any of the components of ${\bf y}$ are negative, then an alternate second condition is that ${\bf y}\cdot{\bf f}$ should be convex.  [If we were seeking a minimum, we should change concave to convex and negative to positive in the above, because $Q$ would be transformed to $-Q$.]  We confirmed that Mangasarian's sufficiency conditions are satisfied by the bang-bang solution whether or not a low-density region is assumed for the neutron star.

An equivalent sufficiency condition would be $\sigma_M>0$ for all $\mathcal{E}>\mathcal{E}_{low}$, because we must then have $u=1$ and the Hamiltonian attains its largest possible value. If $\sigma_M<0$ for some $\mathcal{E}$ range, then in that range $u=0$ and the Hamiltonian vanishes, and so would not be optimal. An alternative, therefore, to determining the convexity of ${\bf y\cdot f}$ is to calculate the costate vector and switching function, and these are shown in Fig. \ref{eq:switch} for the maximum mass case for both the self-bound case in which $P_{low}=0$ and in the case where there is a prescribed low-density region.  
For the self-bound star,   $P=\mathcal{E}-\mathcal{E}_{low}$ with $n_{low}=0.24$ fm$^{-3}$, $\mathcal{E}_{low}=0.232$ GeV fm$^{-3}$. and $P_{low}=0$.  For the case of a neutron star with a typical crust and low-density region we chose the central values determined from N$^3$LO \cite{Drischler_2021}) with $n_{low}=0.24$ fm$^{-3}$ and $P_{low}\simeq 9$ MeV fm$^{-3}$.  As Ref. \cite{Lattimer2011} showed, in the self-bound maximum mass case, $\mathcal{E}_{max}=\mathcal{E}_c=3.036\mathcal{E}_{low}$ and $P_{max}=P_c=2.036\mathcal{E}_{low}$.  It is also found that $M_{max}=0.08513(c^4/G^{3/2})/\sqrt{\mathcal{E}_{low}}=3.34M_\odot$ for the chosen $\mathcal{E}_{low}$, and $\beta_{max}=0.354$.
 In turn, the resulting $M-R$ curves are shown in Fig. \ref{fig:boundary}, where it can be noted that, in contrast to the behaviors of the co-state vector and switching function, the $M$-$R$ curves are quite different.  While the two values of $M_{max}$ differ only slightly, the two values of $R_{max}$ differ by about 0.5 km, and the self-bound case gives the larger maximum compactness $\beta$.  
[We note the following typos in Ref. \cite{Rhoades1974}: first, $y_1$ and $y_3$ are reversed, and second, the plus signs should be minus signs.]   

\section{Radius Optimization}
In the case of radius extremization, we have $\Phi_R(x(\mathcal{E}_{low}),\mathcal{E}_{low})=\Delta R$ [defined in Eq. (\ref{eq:radius})], $\phi_R=-u/A$ and ${\bf f}$ remains unchanged. 
The Hamiltonian $H_R$ is similar to that of the maximum mass case, 
\begin{equation}
    H_R =\left[y_{R,P}+y_{R,m} \frac{B}{A}+(y_{R,r}-1)\frac{1}{A}\right]u \equiv \sigma_R u,
\label{eq:switchr}
\end{equation}
which defines the switching function $\sigma_R$.  
In turn, the expressions for the Lagrange multipliers are
\begin{eqnarray}
    \frac{dy_{R,P}}{d\mathcal{E}} &=&-\frac{\partial H_R}{\partial P}=-\bigg[y_{R,m}B+y_{R,r}-1\bigg]\frac{\partial}{\partial P}\frac{1}{A}u, \nonumber\\
    \frac{dy_{R,m}}{d\mathcal{E}} &=&-\frac{\partial H_R}{\partial m}=-\bigg[y_{R,m}B+y_{R,r}-1\bigg]\frac{\partial}{\partial m}\frac{1}{A}u, \nonumber\\
    \frac{dy_{R,r}}{d\mathcal{E}} &=&-\frac{\partial H_R}{\partial r}=-\left[y_{R,m}\frac{\partial}{\partial r}\frac{B}{A}+\left(y_{R,r}-1\right)\frac{\partial}{\partial r}\frac{1}{A}\right]u, \label{eq:costate_r}
\end{eqnarray}
The Hamiltonian is again proportional to $u$, so the necessary and sufficient conditions for extremization are once again the bang-bang solution, $u=1$ for $\mathcal{E}_{low}\le\mathcal{E}\le\mathcal{E}_c$.  We find the behavior of $y_{R,m}$ and $y_{R,r}$ to be more complicated than in the maximum mass case, and they each change signs within the star. One can also show in this case
\begin{equation}
    {d\sigma_R\over d\mathcal{E}}={4\pi r^2Py_{R,m}-(y_{R,r}-1)\over A(P+\mathcal{E})}.
    \label{eq:dsigmaR}
\end{equation}
In analogy to Eq. (\ref{eq:mcrust}) we find the thickness of the low-density region to be
\begin{equation}\Delta R= \int_{P_{low}}^0{dr\over dP}dP = \int_0^{P_{low}}{r\bar r\over Gm(\mathcal{E}+P)}dP\simeq{\Gamma\over\Gamma-1}{2RP_{low}\over \beta\mathcal{E}_{low}}\left(1-2\beta\right),
\end{equation}
assuming $P<<\mathcal{E}$ and approximately proportional to $\mathcal{E}^\Gamma$ within the low-density region, where $\Gamma\simeq2$.
The transversality conditions then indicate the costate boundary conditions for the normal NS are
\begin{equation}
{\bf y}_R(\mathcal E_{low})=\left({\partial\Delta R\over\partial{\bf x}}\right)_{\mathcal{E}_{low}}\simeq{4R\over \beta\mathcal{E}_{low}}\left[1-2\beta,-{P_{low}\over M},{2P_{low}\over R}\left(1-\beta\right)\right].\label{eq:rbound}\end{equation}
In the case of a self-bound star, ${\bf y}_R(\mathcal E_{low})=[0,0,0]^T$.

We again find $\sigma_R>0$ for all $\mathcal{E}$, so the bang-bang solution with $u=1$ for all $\mathcal{E}\mathcal>\mathcal{E}_{low}$ corresponds to the maximum radius for arbitrary $\mathcal{E}_c$.  Since the value of $\mathcal{E}_c$ determines the stellar mass $M$, this solution also determines the maximum radius for a given stellar mass.
Note that the $M-R$ curve generated for the maximum radius case is identical to that for the maximum mass case.

The minimum radius for a given $\mathcal{E}_c$ is formally trivial: since $\sigma_R>0$, one requires $u=0$ for $\mathcal{E}_{low}<\mathcal{E}<\mathcal{E}_c$, so that $R_{min}=\Delta R$.
However, in this case, one would also obtain $M=M_{low}$, which we've already explained is much less than the minimum stable neutron star mass and therefore unrealistic. To enforce the additional constraint that  $M$ has to exceed $\sim1M_\odot$, the smallest mass believed to be achieved by neutron stars in Nature, and since the {\it bang-bang solution} must apply, $u=1$ in the central regions of the star, $\mathcal{E}_{k}\le\mathcal{E}\le\mathcal{E}_{c}$, and $u=0$ in the intermediate range $\mathcal E_{low}<\mathcal E<\mathcal E_k$ comprising a 'mantle' (which has no radial extent since $dr/d\mathcal{E}=0$ there).  The value of $\mathcal E_k$ is determined by the requirement that $M\ge1M_\odot$. 

But even this would not be realistic unless $M_{max}$ of the resulting $M-R$ curve exceeds $M_{obs}\simeq2M_\odot$, the largest accurately-measured neutron star mass set by pulsar timing observations.  Effectively, we require that $M_{max}\ge M_{obs}$, so that $\mathcal{E}_k\ge\mathcal{E}_{crit}$, where $\mathcal E_{crit}$ is set by the requirement that $M_{max}=M_{obs}$.
If $M_{max}$ is set to a larger mass than $M_{obs}$, i.e., $\mathcal{E}_c>\mathcal{E}_{crit}$, then $R$ will have to be larger at every mass than in the case in which $\mathcal{E}_c=\mathcal{E}_{crit}$.
Thus, the solution having $u=0$ for $\mathcal{E}_{low}\le\mathcal{E}\le\mathcal{E}_{crit}$ and $u=1$ for $\mathcal{E}_{crit}\le\mathcal{E}\le\mathcal{E}_c$ determines the minimum possible radius at every mass.

\section{Moment of Inertia Optimization}
The moment of inertia, for a slowly uniformly rotating configuration, is, to lowest order,
\begin{equation}
 I={8\pi\over3c^2} \int_0^R r^5j\omega{\mathcal{E}+P\over r-2Gm/c^2}dr={8\pi c^2\over3G}\int_{\mathcal{E}_{low}}^{\mathcal{E}_c}{r^6j\omega ud\mathcal{E}\over mc^2+4\pi r^3P}+I_{low}\equiv\int_{\mathcal{E}_{low}}^{\mathcal{E}_c}D(\mathcal{E},P,m,r,j,\omega)ud\mathcal{E}+I_{low},  
\label{eq:mom}\end{equation}
where $j(\mathcal{E},P,m,r)=1/\sqrt{g_{tt}g_{rr}}$ with the metric functions $g_{tt}$ and $g_{rr}=[1-2Gm/(rc^2)]^{-1}$, respectively, and  
satisfies
\begin{equation}
    {1\over j}{dj\over dr}\equiv{j^\prime\over j}=-4\pi r^2{G(\mathcal{E}+P)\over \bar r}
\label{eq:j}\end{equation}
with boundary condition $j(r=R)\equiv j_R=1$.  
$\omega$ is related to the metric function $g_{0\phi}$, and is given by the solution of the differential equation
\begin{equation}
    {1\over jr^4}{d\over dr}\left(r^4j{dw\over dr}\right)={d^2\omega\over dr^2}+{d\omega\over dr}\left({4\over r}+{1\over j}{dj\over dr}\right)=-{4\over r}{\omega\over j}{dj\over dr},
\label{eq:omega}\end{equation}
with the boundary conditions $d\omega/dr=0$ at $r=0$ and 
\begin{equation}
\omega(r=R)=1- 2GI/(R^3c^2).
\label{eq:wbound}\end{equation}
It is convenient to  introduce the auxiliary variable $z=d\ln\omega/d\ln r$, which can be shown to satisfy 
\begin{equation}
    {dz\over dr}\equiv z^\prime=-{j^\prime\over j}(4+z)-{z\over r}(3+z)
\label{eq:dzdr}
\end{equation}
with $z(r=0)=0$.  Thus we can replace $\omega$ with $z$ in ${\bf x}^T=[P,m,r,j,z]$ and $D({\bf x},\mathcal{E})$.  The evolution in this case becomes ${\bf f}^T=[1,B/A,1/A,j^\prime/A,z^\prime/A]u$.

\begin{figure}
    \centering    \vspace*{-.1cm}
\hspace*{-2.7cm}\includegraphics[width=0.6\linewidth,angle=180]{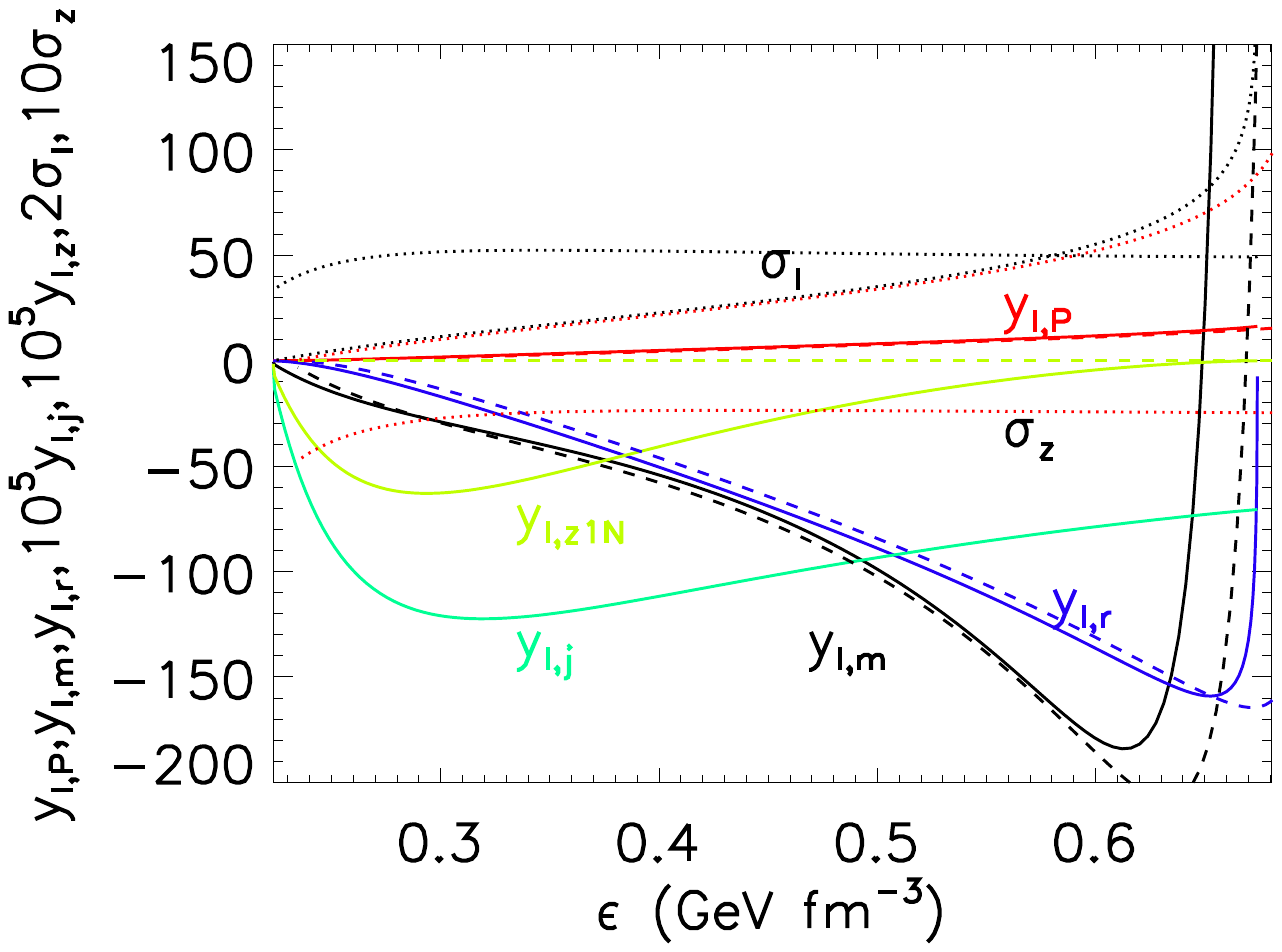}
\hspace*{-2.25cm}\includegraphics[width=0.6\linewidth,angle=180]{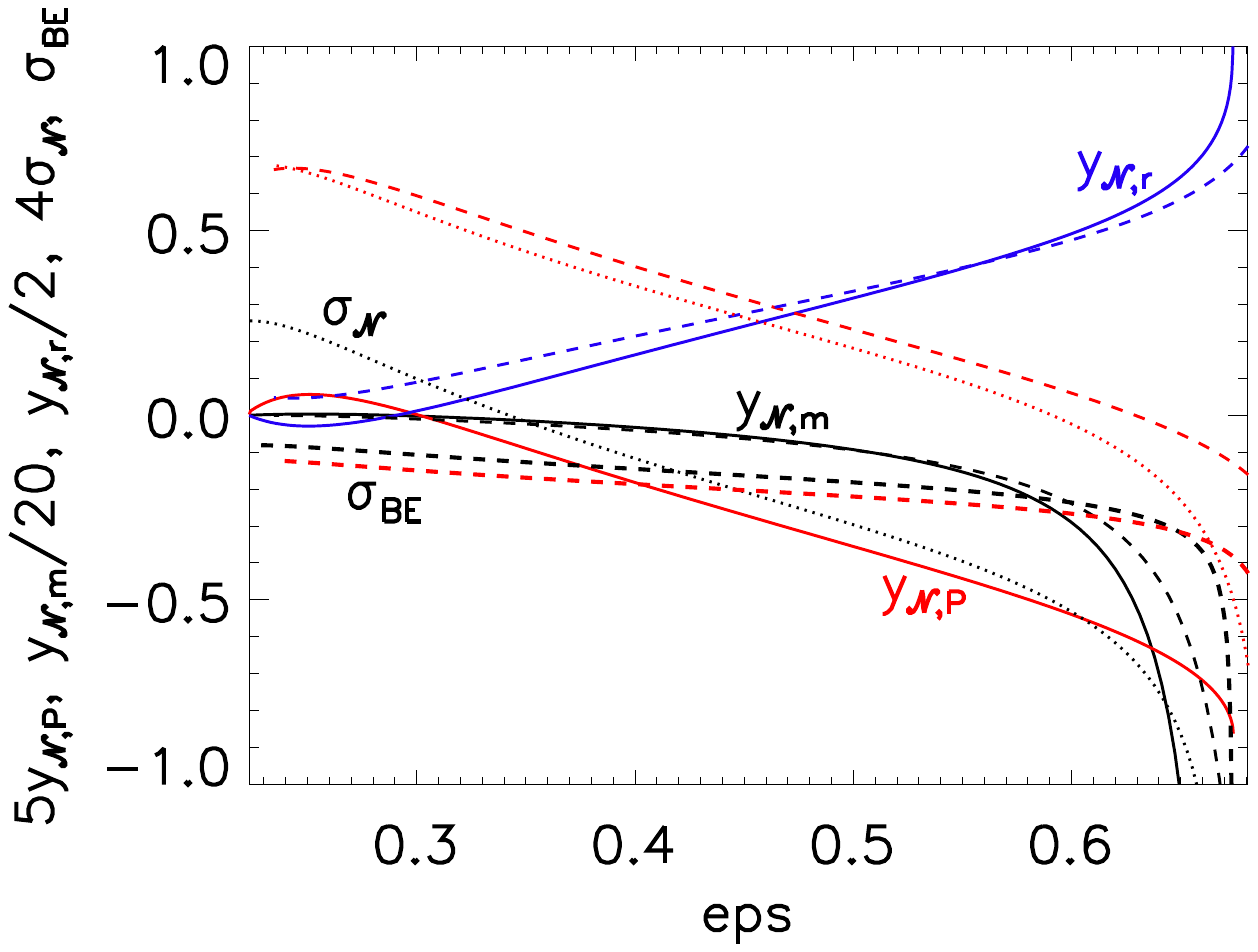}
\hspace*{-3cm}
\vspace*{-1cm}
\caption{The same as Fig. \ref{fig:switch} except for the moment of inertia (left panel) and the total baryon number and binding energy (right panel)}. 
\label{fig:switch1}
\end{figure}
The Hamiltonian $H_I$ is given by Eq. (\ref{eq:ham}), where
\begin{equation}    \phi_I(x(t),u(t),t)=D(x(t),t)u,\qquad\Phi_I=I_{low}.
\end{equation}
The Hamiltonian, $H_I$, being linear in $u$, means Pontryagin's Principle applies analogously as in the case of the radius despite its greater complexity.  Therefore, the maximum and minimum values of $I$, for a given mass $\mathcal{E}_c$, and thus, $M$, and, in the case of the minimum, a given lower limit $M_{obs}$ to $M_{max}$, are determined by the same bang-bang solutions.  We can identify
\begin{equation}
    H_I={\bf y}_I\cdot{\bf f}+\phi_I=\left[y_{I,P}+y_{I,m}{B\over A}+{y_{I,r}\over A}
    +y_{I,j}\frac{j^\prime}{A}+
    y_{I,z}\frac{z^\prime}{A}
+D(\mathcal{E},P,m,r, j, z)\right]u\equiv\sigma_Iu.
\end{equation}
The components of the costate vector ${\bf y}_I^T=[y_{I,P},y_{I,m},y_{I,r},y_{I,j},y_{I,z}]$ satisfy
\begin{eqnarray}
    \frac{dy_{I,P}}{d\mathcal{E}} &=&-\frac{\partial H_I}{\partial P}=-\left[(y_{I,m}B+y_{I,r})\frac{\partial}{\partial P}\frac{1}{A}+\left(y_{I,j}-j[4+z]y_{I,z}\right)
    \frac{\partial}{\partial P}\left(\frac{j^\prime}{A}\right)+\frac{\partial D}{\partial P}\right]u, \nonumber\\
    \frac{dy_{I,m}}{d\mathcal{E}} &=&-\frac{\partial H_I}{\partial m}=-\left[\left(y_{I,m}B+y_{I,r}\right)\frac{\partial}{\partial m}\frac{1}{A}+\left(y_{I,j}-j[4+z]y_{I,z}\right)\frac{\partial}{\partial m}\left(\frac{j^\prime}{A}\right)
    +{\partial D\over\partial m}\right]u, \nonumber\\
    \frac{dy_{I,r}}{d\mathcal{E}} &=&-\frac{\partial H_I}{\partial r}=-\left[y_{I,m}\frac{\partial}{\partial r}\frac{B}{A}+y_{I,r}\frac{\partial}{\partial r}\frac{1}{A}+\left(y_{I,j}-j(4+z)y_{I,z}\right)\frac{\partial}{\partial r}\left(\frac{j^\prime}{A}\right)+
    {\partial D\over\partial r}\right]u,
   \nonumber\\
   \frac{dy_{I,j}}{d\mathcal{E}}&=&-\frac{\partial H_I}{\partial j}=-\left[y_{I,j}{j^\prime\over jA}+{D\over j}\right]u,\nonumber\\
   \frac{dy_{I,z}}{d\mathcal{E}}&=&
   -{\partial H_I\over\partial z}=-\left[{y_{I,z}\over A}\frac{\partial z^\prime}{\partial z}+{Dz\over rz^\prime}\right]u\label{eq:costate_i}
\end{eqnarray}
where
\begin{eqnarray}
    {\partial D\over\partial P}&=&-D\left[{4\pi r^3\over mc^2+4\pi r^3P}\right]
    \qquad{\partial D\over\partial m}=-D\left[{c^2\over mc^2+4\pi r^3P}\right]
    ,\qquad
    {\partial D\over\partial r}={6D\over r}\left[{mc^2+2\pi r^3P\over mc^2+4\pi r^3P}\right],\nonumber\\
    {\partial j^\prime\over\partial P}&=&{j^\prime\over\mathcal{E}+P},\qquad{\partial j^\prime\over\partial m}={2Gj^\prime\over\bar r},\qquad{\partial j^\prime\over\partial r}={j^\prime\over r}{3rc^2-4Gm\over \bar r},\qquad{\partial z^\prime\over\partial z}=-{j^\prime\over j}-{3+2z\over r}
    .\end{eqnarray}

$I_{low}$ can be approximated similarly to $M_{low}$ and $\Delta$:  
\begin{equation}
I_{low}=\int_{P_{low}}^0{dI\over dP}dP\simeq{8\pi c^2\over3G}\int_0^{P_{low}}{r^6j\omega dP\over mc^2+4\pi r^3P}\simeq{2R^3j_R\omega_Rc^2\over3G}\ln\left(1+{4\pi R^3P_{low}\over Mc^2}\right)
,
\end{equation}
where we note that $j_R=1$ and $\omega=\omega_R$ at the surface, and assume that $j,\omega, m$ and $r$ don't vary significantly within the low-density region.   
The transversality conditions then provide the normal NS boundary conditions ${\bf y}_I$, 
    \begin{eqnarray}
    {\bf y_I}(\mathcal{E}_{low})
    &=&\left({\partial I_{low}\over\partial{\bf x}}\right)_{\mathcal{E}_{low}}\simeq{8\pi R^5\omega_RP_{low}\over3\beta}\left[{1\over P_{low}},~-{1\over M},~{6\over R},~1,~{z_R\over Rz_R^\prime}\right],
\label{eq:yicrust}
\end{eqnarray}
For the self-bound star, ${\bf y}_I(\mathcal E_{low})=[0,0,0,0]^T$.

  The switching function is shown for the maximum moment of inertia cases for self-bound stars with $P_{low}=0$ and for a star with a low-density mantle and surface regions, in Fig. \ref{fig:switch1}. It is therefore confirmed that the same bang-bang solutions that apply for the radius case are also sufficient conditions for the moment of inertia extremization.

Interestingly, we note that $I$ can also be succinctly expressed as  \cite{Lattimer2016}
\begin{equation}
    I(r)=-{2c^2\over3G}\int_{r=0}^r\omega r^3dj={c^2\over6G}r^4j{d\omega\over dr}={c^2\over6G}r^3j\omega z,
\end{equation}
using Eq. (\ref{eq:j}).
Evaluating this at the surface, and using Eq. (\ref{eq:wbound}),  yields
\begin{equation}
    I(R)={c^2\over G}{R^3j_Rz_R\over6+2j_Rz_R}={c^2\over G}{R^3z_R\over6+2z_R},
\label{eq:Iz}\end{equation}
where $j_R=1$ and $z_R=z(R)$ is given by
\begin{equation}
z_R=\int_0^R{dz\over dr}dr=-\int_{\mathcal{E}_{low}}^{\mathcal{E}_c}{z^\prime(\mathcal{E},P,m,r,z)\over A(\mathcal,P,m,r)}ud\mathcal{E}+\Delta z_{low}
    .\end{equation}
Therefore, the optimization of $I/R^3$ is equivalent to the optimization of $z_R=z(R)$, and, according to Pontryagin's Principle, the necessary condition for optimization is again the bang-bang solution, which also extremizes both $I$ and $R$.  Therefore the extremization of $I$ itself is equivalent to the extremization of $z_R$.   This optimization is, notably, involves a costate vector one dimension smaller than the moment of inertia optimization described above. 

The Hamiltonian for this case is
\begin{equation}    H_z=\left[y_{z,P}+y_{z,m}{B\over A}+y_{z,r}{1\over A}+(y_{z,z}-1){z^\prime\over A}\right]u\equiv\sigma_z u,
\end{equation}
the evolution is ${\bf f}^T=[1,B/A,1/A,z^\prime/A]u$, and the components of the costate vector ${\bf y_z}$ satisfy
\begin{eqnarray}
\frac{dy_{z,P}}{d\mathcal{E}} &=&-\frac{\partial H_z}{\partial P}=-\left[\bigg(y_{z,m}B+y_{z,r}+\left(y_{z,z}-1\right)z^\prime\bigg)\frac{\partial}{\partial P}\frac{1}{A}+{y_{z,P}-1\over A}{\partial z^\prime\over\partial P}\right]u, \nonumber\\
    \frac{dy_{z,m}}{d\mathcal{E}} &=&-\frac{\partial H_z}{\partial m}=-\left[\bigg(y_{z,m}B+y_{z,r}+\left(y_{z,z}-1\right)z^\prime\bigg)\frac{\partial}{\partial m}\frac{1}{A}+{y_{z,m}-1\over A}{\partial z^\prime\over\partial m}\right]u, \nonumber\\
    \frac{dy_{z,r}}{d\mathcal{E}} &=&-\frac{\partial H_z}{\partial r}=-\left[y_{z,m}\frac{\partial}{\partial r}\frac{B}{A}+\bigg(y_{z,r}+\left(y_{z,z}-1\right)z^\prime\bigg)\frac{\partial}{\partial r}\frac{1}{A}+{y_z,r-1\over A}{\partial z^\prime\over\partial r}\right]u, \nonumber\\
    \frac{dy_{z,z}}{d\mathcal{E}}&=&-\frac{\partial H_{z}}{\partial z}=-\left[{y_{z,z}-1\over A}{\partial z^\prime\over\partial z}\right]u.\label{eq:costate_z}
\end{eqnarray}
Needed derivatives in this case include
\begin{equation}
{\partial z^\prime\over\partial P}=-{4+z\over\mathcal{E}+P}{j^\prime\over j},\qquad {\partial z^\prime\over\partial m}=-2G{4+z\over\bar r}{j^\prime\over j},\qquad {\partial z^\prime\over\partial r}=-{4+z\over r}{j^\prime\over j}{3rc^2-4Gm\over\bar r}.
\end{equation}
The boundary conditions require computation of $\Delta z_{low}$, which can be approximated as
\begin{equation}
    \Delta z_{low}=\int_{P_{low}}^0{dz\over dP}dP\simeq {P_{low}\over\mathcal{E}_{low}}\left[{4\pi R^3\mathcal{E}_{low}\over Mc^2}(4+z_R)-2z_R(3+z_R)\left({1\over\beta}-2\right)\right],
\end{equation}
again assuming, in the low-density region, $M, R$ and $z$ don't change significantly and $P\propto\mathcal{E}^2$.  Then the transversality relations imply for the normal NS
\begin{eqnarray}
    {\bf y}_z({\mathcal{E}}_{low})&=&\left({\partial \Delta z_{low}\over\partial{\bf x}}\right)_{\mathcal{E}_{low}}=\bigg[{\Delta z_{low}\over P_{low}},~{P_{low}\over M\mathcal{E}_{low}}\left(-{4\pi R^3\mathcal{E}_{low}\over Mc^2}(4+z_R)+{2z_R(3+z_R)\over\beta}\right),\\\nonumber
&&\hspace*{-1in}{2P_{low}\over R\mathcal{E}_{low}}\left({6\pi R^3\mathcal{E}_{low}\over Mc^2}(4+z_R)-{z_R(3+z_R)\over\beta}\right),~{P_{low}\over\mathcal{E}_{low}}\left({4\pi R^3\mathcal{E}_{low}\over Mc^2}-(6+4z_R)\left({1\over\beta}-2\right)\right)    \bigg].
\end{eqnarray}
For the self-bound star, ${\bf y}_z(\mathcal E_{low})=[0,0,0,0]^T$.

We find that the switching function $\sigma_z$, also displayed in Fig. \ref{fig:switch1}, is always negative, unlike the behavior of $\sigma_I$, since in this case minimizing $I/R^3$ is tantamount to maximizing $I$ for a given $\mathcal{E}_c$ or $M$.

\section{Binding Energy Optimization}
Another structural quantity that can be addressed by this method is the binding energy, which is the difference between the rest mass energy of the baryons and the gravitational mass energy,
\begin{equation}
    {\rm BE}=\left({\cal N}m_b-M\right)c^2
\end{equation}
where the total number of baryons in the star is
\begin{equation}
    {\cal N}=\int_0^R4\pi{n\over\sqrt{1-2Gm/(rc^2)}}r^2dr\equiv-\int_{\mathcal{E}_{low}}^{\mathcal{E}_c}{F(\mathcal{E},P,m,r)u\over A(\mathcal{E},P,m,r)}d\mathcal{E}+{\cal N}_{low},
\label{eq:N}\end{equation}
with $n(P)$ being the baryon number density, determined from the First Law of Thermodynamics $dn/d\mathcal{E}=n/(\mathcal{E}+P)$, and $F(\mathcal{E},P,m,r)=4\pi r^2n/\sqrt{1-2Gm/(rc^2)}$.

The binding energy is thus
\begin{equation}
    BE/c^2={\cal N}m_b-M=-\int_{\mathcal{E}_{low}}^{\mathcal{E}_c}{{\cal F}(\mathcal{E},P,m,r)u\over A({\mathcal{E},P,m,r})}d\mathcal{E}+BE_{low}/c^2,
\end{equation}
 where ${\cal F}=Fm_b-B$. We first seek to extremize the baryon number of the star ${\cal N}$.  The state variable vector and evolution are the same as for the mass optimization.
The  Hamiltonian is
\begin{equation}
    H_{\cal N}=\left[y_{{\cal N},P}+y_{{\cal N},m}{B\over A}+y_{{\cal N},r}{1\over A}-{F\over A}\right]u
    ,
\label{eq:hamn}\end{equation}
which is linear in $u$ and so Pontryagin's Principle should then apply.

The components of the costate vector ${\bf y}_{\cal N}$ satisfy
\begin{eqnarray}
    \frac{dy_{{\cal N},P}}{d\mathcal{E}} &=&-\frac{\partial H_{\cal N}}{\partial P}=-\left[\left(y_{{\cal N},m}B+y_{{\cal N},r}-F\right){\partial\over\partial P}{1\over A}-{1\over A}{\partial F\over\partial P}\right]u
    , \nonumber\\
\frac{dy_{{\cal N},m}}{d\mathcal{E}} &=&-\frac{\partial H_{\cal N}}{\partial m}=-\left[\left(y_{{\cal N},m}B+y_{{\cal N},r}-F\right){\partial\over\partial m}{1\over A}
    -{1\over A}{\partial F\over\partial m}\right]u, \nonumber\\
    \frac{dy_{{\cal N},r}}{d\mathcal{E}} &=&-\frac{\partial H_{{\cal N}}}{\partial r}=-\left[y_{{\cal N},m}\frac{\partial}{\partial r}\frac{B}{A}+\left(y_{{\cal N},r}-F\right)\frac{\partial}{\partial r}\frac{1}{A}-{1\over A}{\partial F\over\partial r}\right]u,
  \end{eqnarray}
where
\begin{eqnarray}
{\partial F\over\partial P}={F\over{u(\mathcal{E}+P)}},\qquad{\partial F\over\partial m}&=&{FG\over\bar r},\qquad
    {\partial F\over\partial r}={F\over r}\left(2-{Gm\over\bar r}\right).
    \end{eqnarray}
We can approximate ${\cal N}_{low}$ analogously to $M_{low}$ and $I_{low}$ as
\begin{equation}
{\cal N}_{low}=-\int_0^{P_{low}}{d{\cal N}\over dP}dP\simeq {2\pi R^3\over\beta}{n_{low}P_{low}\over\mathcal{E}_{low}}\sqrt{1-2\beta},
\end{equation}
assuming $m$ and $r$ don't vary significantly and $P\propto\mathcal{E}^\Gamma$ with $\Gamma\simeq2$ within the low-density region, $4\pi R^3P_{low}<<Mc^2$, and $P_{low}<<\mathcal{E}_{low}$.  The transversality conditions then yield for the normal NS
    \begin{eqnarray}
    {\bf y_{\cal N}}(\mathcal{E}_{low})
        &=&\left({\partial {\cal N}_{low}\over\partial{\bf x}}\right)_{\mathcal{E}_{low}}\simeq{\cal N}_{low}\left[{1\over P_{low}},~-{1-3\beta \over M(1-2\beta)},~{4-7\beta\over R(1-2\beta)}\right].
\label{eq:ncrust}
\end{eqnarray}
For the self-bound star, ${\bf y}_{\cal N}(\mathcal E_{low})=[0,0,0]^T$.

The baryon number switching function is shown in Fig. \ref{fig:switch1}, for the maximum mass cases of self-bound stars with $P_{low}=0$ and stars with a low-density region.  The switching function changes sign in both cases.  Thus, optimization of ${\cal N}$ does not involve the same {\it bang-bang} solution as for $R$.  However, the switching function for the binding energy itself, $\sigma_{BE}=\sigma_{\cal N}m_b-\sigma_M$, is negative, as is displayed in Fig. \ref{fig:switch1}. This indicates that the same {\it bang-bang} solution that maximizes $R$ and $I$ minimizes BE for a given $\mathcal{E}_c$ or $M$.

\section{Tidal Deformability Optimization}The dimensionless tidal deformability \cite{Hinderer2010,Postnikov2010} is
\begin{equation}
\Lambda={16\over15}(1-2\beta)^2{2(1-\beta)-w_R(1-2\beta)\over{\cal R}(\beta)+w_R{\cal S}(\beta)},
\end{equation}
with
\begin{eqnarray}
{\cal R}(\beta)&=&4\beta(3-12\beta+13\beta^2-2\beta^3+2\beta^4)+6(1-2\beta)^2(1-\beta)\ln(1-2\beta),\cr
{\cal S}(\beta)&=&-(1-2\beta)\left[2\beta(1-\beta)\left(3-6\beta-2\beta^2\right)+3(1-2\beta)^2\ln(1-2\beta)\right]
.\label{eq:calr}    \end{eqnarray}
$w_R=w(R)$ is the surface value of the function $w$ determined from the differential equation
    \begin{equation}
{dw\over dr}=-{w^2\over r}-{c^2(w-6)\over\bar r}-{4\pi Gr^2\over\bar r c^2}{\cal B}(\mathcal E, P, w, u)+{4{\cal A}(m,r,P)^2\over r},
\label{eq:wp}\end{equation}
where ${\cal A}(m,r,P)$ and ${\cal B}(\mathcal E, P, w, u)$ are given in Eq. (\ref{eq:cala}).  $w$ has the boundary condition $w(r=0)=2$.  $w_R$ is calculated from Eq. (\ref{eq:wr}).
The functions ${\cal A}(m,r,P)$ and ${\cal B}(\mathcal E, P, w, u)$ are
\begin{equation}
    {\cal A}={Ar\over\mathcal{E}+P}=-{G\over c^2}{mc^2+4\pi r^3P\over\bar r},\qquad
{\cal B}=5\mathcal{E}+9P-w(\mathcal{E}-P)+{\mathcal{E}+P\over u}.
\label{eq:cala}\end{equation}
When a first-order phase transition exists, in which
a discontinuity $\Delta\mathcal{E}_t$ occurs at the radius $R_t$ where the
pressure and enclosed mass are $P_t$ and $M_t$, respectively,
and $u=0$ within the transition, this term is problematic.  It can be shown that the correct integration of $dw/dr$ introduces the contribution 
\begin{equation}
    \Delta w =-4\pi{\Delta\mathcal{E}_tR_t^3\over M_tc^2}
\label{eq:deltaw}    \end{equation}
\cite{Postnikov2010} which must be added to $w$ at the radius $R_t$.  Therefore, in the self-bound case where the surface pressure is zero and the energy density is $\mathcal{E}_{low}$, the discontinuity $\Delta\mathcal{E}_t=\mathcal{E}_{low}$ exists, and the correction $\Delta w=-4\pi\mathcal{E}_{low}R^3/(Mc^2)$ applies.  In the minimum radius case, the surface energy density discontinuity is, instead, $\Delta\mathcal{E}_t=\mathcal{E}_{k}$.  In the maximum radius case
of a neutron star with a low-density outer region, we have $\Delta\mathcal{E}_t=0$ at $R_t=R-\Delta$, while in the minimum radius case, we have $\Delta\mathcal{E}_t=\mathcal{E}_k-\mathcal{E}_{low}$ at the same radius. 
\begin{figure}
    \centering    \vspace*{-.1cm}
\includegraphics[width=0.65\linewidth,angle=180]{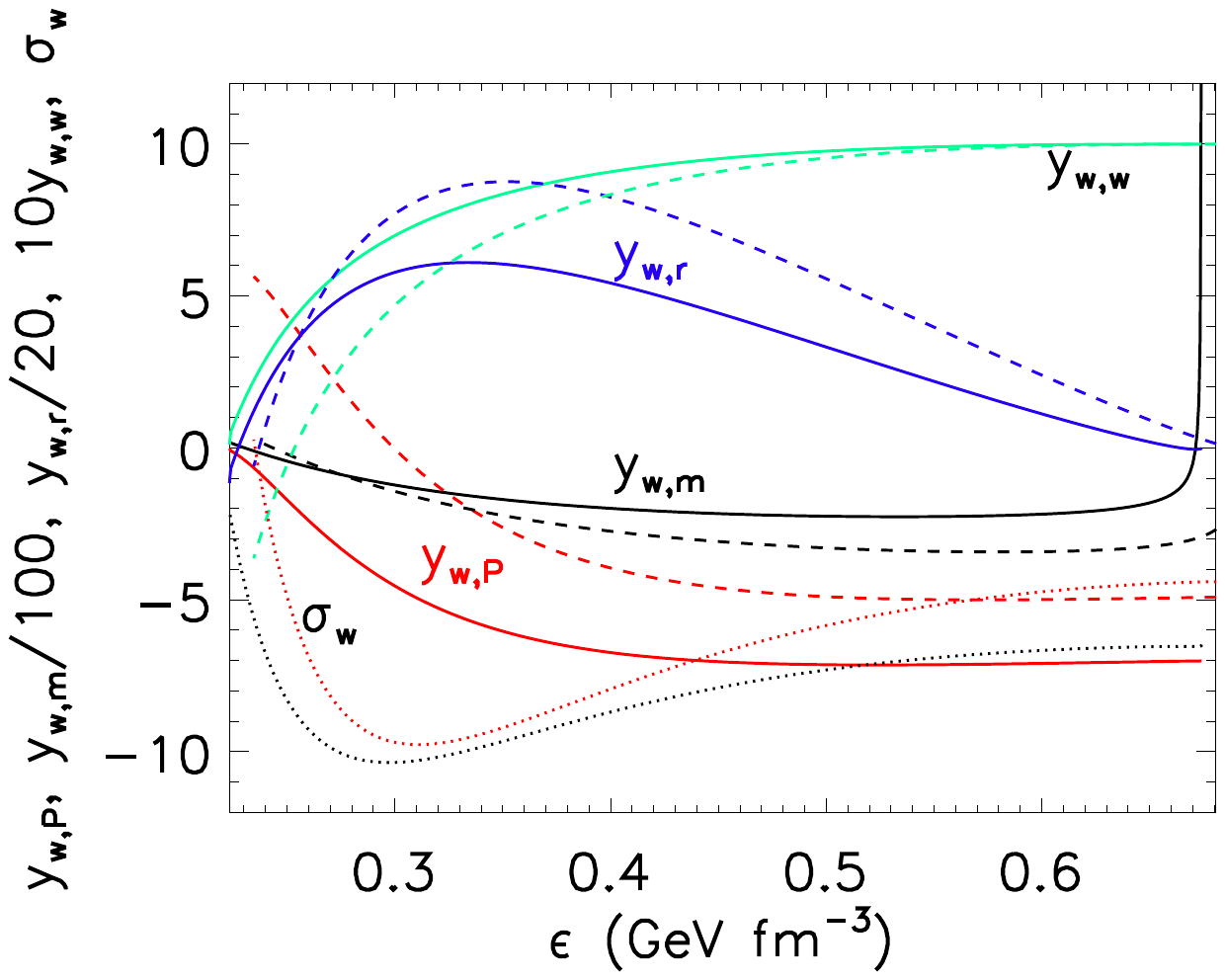}
\vspace*{-1cm}
\caption{The left panel is the same as in Fig. \ref{fig:switch} except for the tidal deformability related variable $w$  
} 
\label{fig:switch2}
\end{figure}

We identify a pseudo-running payoff function $\phi_w=dw/d\mathcal E=(dw/dr)u/A$, with the associated state variable ${\bf x}=[P,m,r,w]^T$.  This case is thus analogous to the alternative formulation of the extremization of the moment of inertia, which involved the optimization of $z_R$.  The evolution ${\bf f}^T=[1,B/A,1/A,w^\prime/A]u$ has four dimensions as in the alternate moment of inertia case.  The Hamiltonian for this case is
\begin{equation}    H_w=\left[y_{w,P}+y_{w,m}{B\over A}+{y_{w,r}\over A}+{y_{w,w}-1\over A}{dw\over dr}\right]u\equiv\sigma+\sigma_w u.
\end{equation}
Note the existence of a term proportional to $1/u$ in ${\cal B}$. Therefore $\phi_w$ and $H_w$ are affine in $u$, instead of linear in $u$ as in all the other cases considered.  Nevertheless, Pontryagin's Principle remains applicable to the extremization of $w$.  The same bang-bang solution corresponding to the maximization (minimization) of the radius gives, in this case, the minimization (maximization) of $w_R$, and the maximization (minimization) of the tidal deformability, for a given $\mathcal E_c$ or $M$ for both the self-bound and normal NS cases.  This transpires since it is evident from Eq. (\ref{eq:wp}) that $\Lambda$ is a decreasing function of $w_R$.  

The components of the costate vector $y_w$ satisfy
\begin{eqnarray}
    \frac{dy_{w,P}}{d\mathcal{E}} &=&-\frac{\partial H_w}{\partial P}=-\left[\bigg(y_{w,m}B+y_{w,r}+\left(y_{w,w}-1\right)w^\prime\bigg)\frac{\partial}{\partial P}\frac{1}{A}+{y_{w,w}-1\over A}{\partial w^\prime\over\partial P}\right]u, \nonumber\\
    \frac{dy_{w,m}}{d\mathcal{E}} &=&-\frac{\partial H_w}{\partial m}=-\left[\bigg(y_{w,m}B+y_{w,r}+\left(y_{w,w}-1\right)w^\prime\bigg)\frac{\partial}{\partial m}\frac{1}{A}+{y_{w,w}-1\over A}{\partial w^\prime\over\partial m}\right]u, \nonumber\\
    \frac{dy_{w,r}}{d\mathcal{E}} &=&-\frac{\partial H_w}{\partial r}=-\left[y_{w,m}\frac{\partial}{\partial r}\frac{B}{A}+\bigg(y_{w,r}+\left(y_{w,w}-1\right)w^\prime\bigg)\frac{\partial}{\partial r}\frac{1}{A}+{y_{w,w}-1\over A}{\partial w^\prime\over\partial r}\right]u, \nonumber\\
    \frac{dy_{w,w}}{d\mathcal{E}}&=&-\frac{\partial H_{w}}{\partial w}=-\left[{y_{w,w}-1\over A}{\partial w^\prime\over\partial w}\right]u,\label{eq:costate_w}
\end{eqnarray}
where the extra required derivatives are
\begin{eqnarray}
{\partial w^\prime\over\partial P}&=&-{4\pi Gr^2\over\bar r c^2}\bigg[\left(9+w+{1/ u}\right)+8{\cal A}\bigg]\\\nonumber
{\partial w^\prime\over\partial m}&=&-{2Gc^2\over\bar r^2}\left[w-6+{4\pi Gr^2\over c^4}{\cal B}+{4{\cal A}\bar r\over rc^2}\left(1-2{\cal A}\right)\right]\\\nonumber
{\partial w^\prime\over\partial r}&=&{w^2\over r^2}+{c^4(w-6)\over\bar r^2}
+{4\pi Gr\over\bar rc^2}\left[{\cal B}\left({rc^2\over\bar r}-2\right)-24{\cal A}P\right]-\left({2{\cal A}\over r}\right)^2\left(1+{2rc^2\over \bar r}\right) \\\nonumber
{\partial w^\prime\over\partial w}&=&-{2w\over r}-{c^2\over\bar r}+{4\pi Gr^2(\mathcal{E}-P)\over\bar r c^2}.
\end{eqnarray}

For a self-bound star, $\Delta w_{low}=\Delta_w$ given by Eq. (\ref{eq:deltaw}), while for a normal NS, $\Delta w_{low}$ can be approximated as
\begin{equation}
    \Delta w_{low}=\int_{P_{low}}^0{dw\over dP}dP\simeq 
-\left[{w_R^2(1-2\beta)\over\beta}+{w_R-6\over\beta}-{4\beta\over1-2\beta}\right]{2P_{low}\over\mathcal{E}_{low}}-{4\pi R^3\over Mc^2}\left(9{P_{low}+\mathcal{E}_{low}}\right),
\end{equation}
assuming that, in the low-density region, $m,r$ and $w$ don't change significantly and $P\propto\mathcal{E}^2$.  Note that in the self-bound case with $P_{low}=0$ and a surface energy density discontinuity $\Delta\mathcal E=\mathcal E_t$, one recovers $\Delta w_{low}=\Delta w$.
The transversality relations imply, for the normal NS case,
    \begin{eqnarray}
    {\bf y_w}(\mathcal{E}_{low})       &=&\left({\partial \Delta w_{low}\over\partial{\bf x}}\right)_{\mathcal{E}_{low}}\simeq \bigg[-\left(w_R^2{1-2\beta\over\beta}+{w_R-6\over\beta}-{4\beta\over1-2\beta}\right){2\over\mathcal{E}_{low}}-{36\pi R^3\over Mc^2},\\\nonumber
    \hspace*{-1.5in}&&{1\over M}\left[\left({w_R^2+w_R-6\over\beta}+{4\beta\over(1-2\beta)^2}\right){2P_{low}\over\mathcal{E}_{low}}+{4\pi R^3\over Mc^2}(9P_{low}+\mathcal{E}_{low})\right],\\\nonumber
    \hspace*{-2in}&&-{1\over R}\left[\left({w_R^2+w_R-6\over\beta}+{4\beta\over(1-2\beta)^2}\right){2P_{low}\over\mathcal{E}_{low}}+{12\pi R^3\over Mc^2}(9P_{low}+\mathcal{E}_{low})\right],\\\nonumber
&&-\left(1+2w_R(1-2\beta)\right){2P_{low}\over\beta\mathcal{E}_{low}}\bigg].
\label{eq:pcrust}
\end{eqnarray}
For the self-bound case $\partial\Delta_w/\partial P=0$ and the other 3 components are given by Eq. (\ref{eq:pcrust}) with $P_{low})$ set to zero.

The switching function $\sigma_w$ and the components of the costate vector $y_w$ are displayed in Fig. \ref{fig:switch2} for the cases of radius maximization and minimization at a given $M$.  Note the switching function for both self-bound and normal NSs are negative everywhere, and for self-bound stars are negative everywhere.  Therefore, the same {\it bang-bang} solution that maximizes (minimizes) the radius minimizes (maximizes) $w_R$, and due to the inverse relationship between $w_R$ and $\Lambda$, maximizes (minimizes) $\Lambda$.  
The bounds of $\Lambda$ as a function of $M$ are shown in Fig. \ref{fig:BELboundary},
confirming these relationships.  We emphasize the $\Lambda$ boundaries for normal NSs are sensitive to the properties of the assumed low-denstiy region.

\section{Compatibility with pQCD Calculations}

\begin{figure}[t]
    \centering
    \vspace{-1cm}
\includegraphics[width=0.8\linewidth,angle=180]{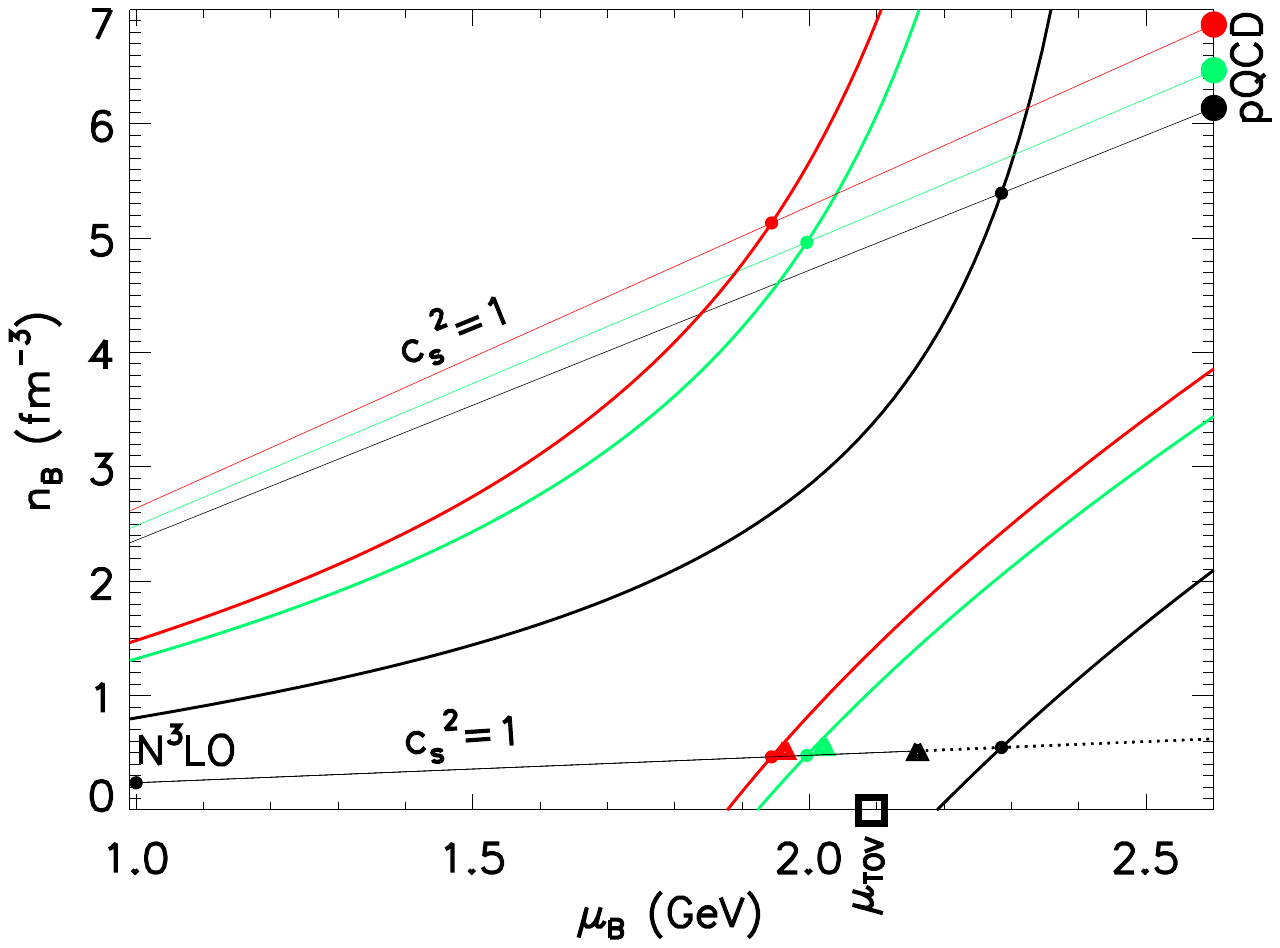}
\vspace{-1cm}
\caption{Bounds imposed by consistency with the pQCD EOS.  The thick lines represent the lower and upper boundaries of $\mu-n$ regions excluded by consistency with the upper (red), central (green) and lower (black) pQCD limits shown as filled circles at $\mu_H=2.6$ GeV.  The filled circle at $\mu_L=1.004$ GeV is the N$^3$LO limit at $n_L=0.024$ fm$^{-3}$.  The lowest thin black line is the bang-bang $u=1$ EOS for the maximum mass EOS, with a central chemical potential $\mu_{\rm TOV}=2.093$ GeV for the maximum mass star indicated by triangles. The upper three thin lines show $u=1$ EOSs passing through the pQCD limits. First-order phase transitions joining the lowest $u=1$ line and the upper lines at the red and green filled circles would satisfy pQCD constraints, as would a lower sound speed EOS progressing to higher $\mu$ on the lower thick red and green curves.
\label{fig:pqcd}}
\end{figure}
Thermodynamic conditions at the low-density boundary of the 'known' EOS are $n_L=0.24$ fm$^{-3}$, $\mu_L=1.004$ GeV, and $P_L=0.009$ GeV fm$^{-3}$.  The corresponding high-density limits from pQCD \cite{Gorda2018, Gorda2021, Komoltsev2022} are centered at $n_H=6.47$ fm$^{-3}$, $\mu_H=2.6$ GeV, and $P_H=3.823$ GeV fm$^{-3}$.  Upper and lower high density limits, both at $\mu_H=2.6$ GeV, are quoted as $n_H=6.87$ fm$^{-3}$ and $n_H=6.14$ fm$^{-3}$, and $P_H=4.284$ GeV fm$^{-3}$ and $P_H=2.334$ GeV fm$^{-3}$, respectively.  An EOS with $u=d\ln\mu/d\ln n=1$ may not be able to join with the high-density limit while also satisfying the thermodynamic constraint Eq. (\ref{eq:muconstraint}).

An EOS with $u=1$ extending from $\mu_L$ to $\mu_H$ will have baryon density and pressure at $\mu_H$  
as given in Eq. (\ref{eq:npqcd}).
However, these target values could be reached if there was a first-order phase transition at a critical chemical potential $\mu_c$ intermediate between $\mu_L$ and $\mu_H$, so long as it satisfies
\begin{equation}
\mu_L<\mu_c\le\sqrt{2(P_H-P_L)+n_L\mu_L-n_H\mu_H\over n_L/\mu_L-n_H/\mu_H}<\mu_H.
\end{equation}
For chemical potentials with $\mu>\mu_c$,  consistency with pQCD can then be accomplished with an EOS having $u\le1$.  For the central pQCD bound, $\mu_c=1.995$ GeV, and for the upper and lower pQCD bounds, $\mu_c=1.943$ GeV and $\mu_c=2.284$ GeV, respectively, as shown in Fig. \ref{fig:pqcd}.  Since we have seen that the central chemical potential for the maximum mass self-bound neutron star having $u=1$ is $\mu_{TOV}=2.093$ GeV, the condition $\mu_{TOV}<\mu_c$ is violated for the upper and central pQCD bounds but not for the lower bound. However, possible violations of the pQCD constraint occur so close to the star's center as to be inconsequential.    Introducing a first-order phase transition at $\mu_c$ triggers the collapse of the star, so that $M_{max}$ is given by $M(\mu_c)$.  Calculations show that $M(\mu_c)/M_{max}\simge0.97$.
Therefore, pQCD constraints play no effective role in the determination of maximums and minimums of neutron star structural quantities.

\section{Application to Alternative Gravity Theories and Dark-Matter Admixed Neutron Stars}
There is a wide range of alternative gravity theories that have been proposed.  In selected cases, the structural equations can be written in forms similar to those for general relativity, with the Hamiltonians and evolutions proportional to $u$.  In those cases, our optimization conditions remain unchanged.  But a large number of alternative gravity theories cannot be so simply expressed.  It remains for future work to deduce the correct optimization conditions for those cases.  

However, a special case of an alternative gravity theory which remains linear in $u$ is Newtonian Gravity.  Despite the fact this theory is not realistic for the description of neutron stars, it is of interest to consider this case.  It is not generally acknowledged that a maximum mass exists in Newtonian gravity, and it is often thought that the existence of the metric term $(1-2Gm/(rc^2))^{-1}$ in  Eq. (\ref{eq:TOV}) is responsible for the existence of a maximum mass in general relativity but not in the Newtonian case.  However, because the Newtonian hydrostatic equilibrium equations are simplifications of the relativistic TOV equations, it trivially follows from the general relativistic situation that a maximum mass also should exist in Newtonian Gravity.  There should also exist minimum and maximum radii, as well as other structural quantities, for a given mass, all given by {\it bang-bang} solutions.   

\begin{figure}
    \centering
\includegraphics[width=0.85\linewidth,angle=180]{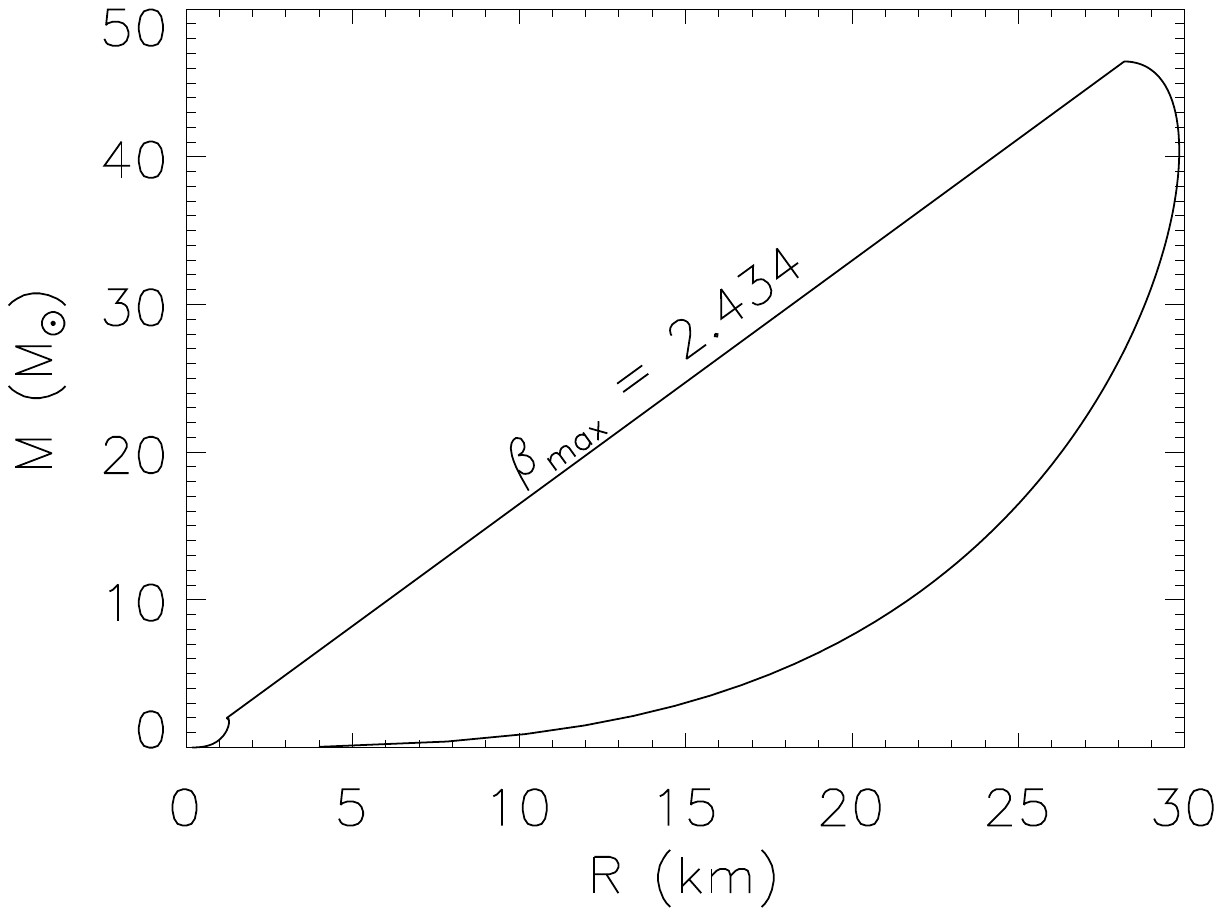}
\vspace*{-1cm}
\caption{The mass and radius bounds of self-bound stars in Newtonian gravity.  The right-hand curve is the maximum radius bound assuming $\mathcal{E}_0=0.225$ GeV fm$^{-3}$ and $P_0=0$, giving $M_{max}=46.47M_\odot$.  The left hand curve is the minimum radius bound assuming $\mathcal{E}_0=0.46$ GeV fm$^{-3}$, giving  $M_{max}=2.0M_\odot$.}
\label{fig:Newt}
\end{figure}

We note that in the cases of both mass and radius, ${\bf x}=[P,m,r]^T$ and
\begin{equation}
\phi_M(m,r,u)={4\pi r^4\over Gm}u, \qquad\phi_R(\mathcal{E},m,r,u)={r^2c^2\over Gm\mathcal{E}}u, \qquad {\bf f}(\mathcal{E},m,r,u)=\left[u,-\phi_M,-\phi_R\right].
\end{equation}
Calculations confirm that $\sigma_M>0$ and $\sigma_R>0$ for all $\mathcal{E}$, just as in the relativistic case.   The maximum mass and maximum radius case is shown in Fig. \ref{fig:Newt} for the same parameters as in Fig. \ref{fig:boundary}.  The same considerations as in the relativistic case apply for the minimum radius case, and we also display those results in Fig. \ref{fig:Newt}, again assuming the minimum maximum mass is $2M_\odot$.  The maximum mass and compactness in the Newtonian case are dramatically larger than in the relativistic case, being 13.89 and 6.89 times larger, respectively, irrespective of the value of the assumed value of the surface energy density $\mathcal{E}_0$ due to scaling.  For the same parameters used in the relativistic case, one finds, in the Newtonian case, $M_{max}=46.47M_\odot$  and $\beta_{max}=2.434$.
For $1.4M_\odot$ stars, the minimum and maximum radius bounds are 1.26 km and 11.66 km, respectively.  Although the Newtonian case is not physically realistic, these results show that the concept of maximum mass is neither due to nor restricted to general relativity.  

The possibility of dark-matter admixed neutron stars can also be investigated by similar considerations as for normal stars.  For simplicity, we here consider the case of a dark-matter admixed self-bound star with no low-density region and no low-density region ($P_{N,low}=0$).  We must distinguish between the thermodynamic quantities associated with normal baryonic matter (subscript $N$) from those associated with dark matter (subscript $D$).  The TOV equations for a dark-matter admixed star can be written as
\begin{equation}
    {dP_N\over dr}=A_0(\mathcal{E}_N+P_N),\qquad {dm_N\over dr}=4\pi r^2{\mathcal{E}_N\over c^2},\qquad {dP_D\over dr}=A_0(\mathcal{E}_D+P_D),\qquad {dm_D\over dr}=4\pi r^2{\mathcal{E}_D\over c^2}.
\label{eq:dark}
    \end{equation}
    where
    \begin{equation}
A_0=-{G\over c^2}{(m_N+m_D)c^2+4\pi r^2(P_N+P_D)\over r[rc^2-2G(m_N+m_D)]}.\label{eq:dark1}
\end{equation}
Therefore
\begin{equation}
{d(P_N+P_D)\over dr}=A_0(\mathcal{E}_N+\mathcal{E}_B+P_N+P_B)\equiv A_1.
\end{equation}
The normal and dark matter equations of state are not connected, so we have two control functions \begin{equation}
u_N={dP_N\over d\mathcal{E}_N},\qquad u_D={dP_D\over d\mathcal{E}_D}.
\end{equation}
The state vector of the system is
${\bf f}^T=[P_N,m_N,r,P_D,m_D]$ and the independent variable is $t=\mathcal{E}_N+\mathcal{E}_D$.  The combined energy densities form the independent variable because the dark matter and baryonic matter extend to two different radii, $R_N=r(P_N=0)\ne R_D=r(P_D=0)$.

The evolution of the system is
\begin{equation}
    \left({d{\bf x}\over d(\mathcal{E}_N+\mathcal{E}_D)}\right)^T={\bf f}^T=\left[u_N,{dm_N\over dP_N}u_N,{u_N+u_D\over A_1},u_D,{dm_D\over dP_D}u_D\right].
\end{equation}
In the self-bound case with no low-density baryonic region, the total mass for given values of the central energy densities $\mathcal{E}_{Nc}$ and $\mathcal{E}_{Dc}$ is
\begin{equation}
M=M_N+M_D=-\int_0^{\mathcal{E}_{Nc}+\mathcal{E}_{Dc}}\left({dm_N\over dP_N}u_N+{dm_D\over dP_D}u_D\right)d(\mathcal{E}_N+\mathcal{E}_D).
\end{equation}
To optimize the total mass, for example, the relevant Hamiltonian is 
\begin{equation}
H_M=\left({dm_N\over dP_N}u_N+{dm_D\over dP_D}u_D\right)+{\bf y}_M^T\cdot{\bf f} \equiv\sigma_{MN}u_N+\sigma_{MD}u_D  
\end{equation}
where the costate vector ${\bf y}_M$
satisfies the equation
\begin{equation}
{d{\bf y}_M\over d(\mathcal{E}_N+\mathcal{E}_D)}=-{\partial H_M\over\partial {\bf x}}.
\end{equation}
Since the evolution ${\bf  f}$ is linear in both control functions, the Hamiltonian is seen to also be linear in both control functions, and, therefore, the optimization of the total mass, for given values of the central densities $\mathcal{E}_{Nc}$ and $\mathcal{E}_{Dc}$, should follow Pontryagin's Principle just as for normal self-bound stars.

Since we  previously found that $\sigma_{MN}>0$ in the absence of dark matter, Pontryagin's Principle implies that $u_N=1$ is one condition for optimization of the mass in the presence of dark matter.  This gives the self-bound configuration.  In the case of dark matter, optimization of total mass will occur when $u_D=1$.  Unless the dark matter pressure vanishes at finite dark matter energy density, the dark matter maximum mass would be infinite.  In the case of so-called mirror dark matter, in which the dark matter equation of state is identical to that of normal matter, then dark matter also forms a self-bound configuration, and $u_D=1$ optimizes the total mass.  We confirmed that in this case, $\sigma_{MD}>0$ is obtained, so that $u_D=1$ is indeed the other sufficient condition for mass maximization.  

We next consider optimization of the normal matter radius, which is an observable quantity.  We have
\begin{equation}
    R_N=-\int_0^{\mathcal{E}_{Nc}+\mathcal{E}_{Dc}}{dm_N\over dP_N}u_Nd(\mathcal{E}_N+\mathcal{E}_D),\qquad H_{R_N}={dm_N\over dP_N}u_N+{\bf y}_{R_N}^T\cdot {\bf f}_{R_N}\equiv\sigma_{R_N}u_N,
\end{equation}
where ${\bf f}_{R_N}=[1,dm_N/dP_N,A^{-1}]u_N$.
Since the Hamiltonian and evolution are both linear in $u_N$, the optimizations of the normal matter radius follow exactly the same prescriptions as for the case without dark matter.

Similarly, the conditions for optimization of  moment of inertia, binding energy and tidal deformability are analogous to those previously obtained, with $u_D=1$ when $u_N=1$, and $u_D=0$ when $u_N=0$.

For the case of self-bound normal and dark configurations, there is only one remaining parameter, namely the ratio of central pressures $\xi=P_{Dc}/P_{Nc}$, usually assumed to lie in the domain $\xi\in[0,1]$.  For alll values of $\xi$, $R_D<R_N$.  It is easy to show that the total maximum mass, and the radius of the maximum mass configuration,  decreases with increasing $\xi$, so that $M_{max}(\xi=1)/M_{max}(\xi=0)=R_{Nmax}(\xi=1)/R_{Nmax}(\xi=0)=\sqrt{1/2}$.  This factor results from the fact that the gravitational potential is doubled for $\xi=1$ compared to $\xi=0$.  It also transpires that the maximum compactness $\beta_{max}=G(M_{Nmax}+M_{Dmax})/(R_{Nmax}c^2)=0.3541$ is the same for all values of $\xi$.  So dark-matter admixed neutron stars cannot be more compact that the limit previously established from self-bound normal matter stars.

Instead of considering mirror dark matter, we can also consider optimizing neutron star structural properties in the case where the dark matter equation of state is fixed.  
As a simple example, 
we considered a generic dark matter equation of state which consists of a non-interacting Fermi gas of particles having mass $m_\chi$. 
In terms of the dark matter Fermi wavenumber $k_{FD}$, the energy density and pressure of dark matter are then
\begin{eqnarray}
    \mathcal{E}_D&=&
{(m_\chi c^2)^4\over\pi^2(\hbar c)^3}\int_0^{x_F}x^2\sqrt{1+x^2}dx={(m_\chi c^2)^4\over8\pi^2(\hbar c)^3}\left[x_F(1+2x_F^2)\sqrt{1+x_F^2}-\sinh^{-1}x_F\right]
,\cr
P_D&=&{(m_\chi c^2)^4\over3\pi^2(\hbar c)^3}\int_0^{x_F}{x^4\over\sqrt{1+x^2}}dx={(m_\chi c^2)^4\over24\pi^2(\hbar c)^3}\left[x_F(2x_F^2-3)\sqrt{1+x_F^2}+3\sinh^{-1}x_F\right],
\end{eqnarray}
where $x_F=\hbar k_{FD}/(m_\chi c)$.
$x_F$ can be eliminated, resulting in the implicit dark-matter EOS $P_D(\mathcal{E}_D)$.  Stellar configurations will depend on the two central pressures $P_{Nc}$ and $P_{Dc}$, the baryonic EOS $P_B(\mathcal{E}_B)$, as well as the dark matter parameter $m_\chi$.
For this particular dark matter EOS, it is known that stable configurations exist in the range $\xi=P_{Dc}/P_{Nc}\simle1$ for any value of $m_\chi$\cite{Kain2021}.
We find that $\sigma_{MN}>0$ obtains for arbitrary $m_\chi$ and $\xi$.  The maximization of the mass thus has the sufficient condition $u_N=1$ for all $\xi$ and $m_\chi$.  Similarly, the optimizations of the radius $R_N$ also have the same sufficient conditions as for the normal matter case.  However, it is possible that $R_D$ can be larger than $R_N$ for some $m_\chi$ and $\xi$ values.  Nevertheless, the maximum compactness for dark-matter admixed stars with a specific dark matter EOS can never exceed the limiting value 0.3541 obtained in the normal matter or self-bound dark-matter admixed neutron star cases.  We therefore conclude that admixing dark matter does not change the optimization conditions for any of the  neutron star structural quantities considered here although the specific values will depend on the dark matter EOS.

\bibliography{ref}
\end{document}